\documentclass[11pt]{article}

\usepackage[T1]{fontenc}
\usepackage{textcomp}
\usepackage[margin=2.4cm]{geometry}
\usepackage{setspace}
\usepackage{parskip}
\usepackage{amsmath,amssymb}
\usepackage{booktabs}
\usepackage{tabularx}
\usepackage{graphicx}
\usepackage{float}
\usepackage{xcolor}
\usepackage{enumitem}
\usepackage[authoryear,round]{natbib}
\usepackage[hidelinks]{hyperref}
\usepackage[capitalise,noabbrev]{cleveref}

\newcommand{\modelname}{PaDCA}

\newcommand{\dci}[3]{\begin{tabular}[t]{@{}c@{}}#1\\[-1pt]{\scriptsize(#2, #3)}\end{tabular}}

\begin{document}

\begin{center}
{\Large\bfseries Anatomical--Metabolic Alignment for Self-Supervised PET/CT Representation Learning\par}
\end{center}

\vspace{1em}

\noindent\textbf{Authors}

\noindent
Rihui Zhang\textsuperscript{1,\textdagger},
Haipeng Zhao\textsuperscript{2,\textdagger},
Chulong Zhang\textsuperscript{3},
Xueling Zhang\textsuperscript{4},
Pulin Sun\textsuperscript{5},
Fang-Fang Yin\textsuperscript{6},
Yuchun Zhu\textsuperscript{2,*},
Yi Yang\textsuperscript{1,*},
Zhenyu Yang\textsuperscript{6,*}

\noindent
\textsuperscript{\textdagger}\,These authors contributed equally to this work.

\vspace{1em}

\noindent\textbf{Affiliations}

\noindent
\textsuperscript{1}\,School of Physics, Wuhan University, Wuhan 430072, China \\
\textsuperscript{2}\,Department of Nuclear Medicine, The First People's Hospital of Kunshan, Kunshan, Jiangsu, China \\
\textsuperscript{3}\,The Hong Kong Polytechnic University, Hong Kong, China \\
\textsuperscript{4}\,Electrical and Computer Engineering Program, Duke Kunshan University, Kunshan, Jiangsu, China \\
\textsuperscript{5}\,The University of Hong Kong, Hong Kong, China \\
\textsuperscript{6}\,Medical Physics Graduate Program, Duke Kunshan University, Kunshan, Jiangsu, China

\vspace{1em}

\noindent\textbf{Corresponding Authors}

\noindent
\textsuperscript{*}\,Co-corresponding authors. \\
Yuchun Zhu, Department of Nuclear Medicine, The First People's Hospital of Kunshan, Kunshan, Jiangsu, China. Email: realzyc@163.com \\
Yi Yang, School of Physics, Wuhan University, Wuhan 430072, China. Email: yangyiys@whu.edu.cn \\
Zhenyu Yang, Medical Physics Graduate Program, Duke Kunshan University, Kunshan, Jiangsu, China. Email: zhenyu.yang@dukekunshan.edu.cn

\vspace{1em}

\noindent\textbf{Abstract}

\noindent
PET/CT interpretation relies on the integration of anatomical and metabolic information, yet most existing self-supervised pretraining methods learn their correspondence indirectly through image reconstruction. Whether explicitly aligning these two modalities provides additional benefits for PET/CT representation learning remains unclear. In this study, we introduced anatomical--metabolic alignment as an additional pretraining objective and developed a Paired Denoising--Contrastive Autoencoder (\modelname{}) to jointly learn modality-specific image representations through denoising reconstruction and cross-modal contrastive alignment. The model was pretrained on fluorine-18 fluorodeoxyglucose (FDG) PET/CT images from 2,320 patients and compared with reconstruction-only and alignment-only pretraining using the same encoder architecture and training data. The pretrained encoders were frozen and evaluated on whole-body lesion segmentation as the primary task, with CT-to-PET synthesis, lesion localization, and Ki-67 classification as additional downstream tasks. On the lesion segmentation test set of 180 patients, \modelname{} reduced the mean false-positive volume by 44.6\% compared with reconstruction-only pretraining (8.63 vs.\ 15.59~mL; Holm-adjusted $p<0.001$). This reduction was predominantly observed in bone and marrow and abdominal organs, which together accounted for 77\% of the total reduction. Importantly, lesion detection was maintained, with detection rates of 60.2\% and 59.3\% for \modelname{} and reconstruction-only pretraining, respectively. In contrast, alignment-only pretraining detected fewer lesions (50.7\%), particularly small lesions and those with low FDG uptake. These differences persisted across probability thresholds. No significant differences were observed in Dice, lesion localization, or Ki-67 classification among the three strategies. Although adding alignment slightly reduced CT-to-PET synthesis performance, these findings demonstrate that anatomical--metabolic alignment complements image reconstruction by improving the anatomical context of metabolic representations and reducing false-positive lesion predictions without compromising lesion detection. The combination of these objectives provides a practical strategy for self-supervised PET/CT representation learning.

\vspace{0.5em}

\noindent\textbf{Keywords:} PET/CT; Self-supervised learning; Anatomical--metabolic alignment; Cross-modal contrastive learning; Denoising reconstruction; Lesion segmentation

\clearpage

\section{Introduction}
\label{sec:introduction}

Positron emission tomography/computed tomography (PET/CT) is widely used for cancer detection, staging, treatment planning, and response assessment~\citep{beyer2000petct,boellaard2025eanm,wahl2009percist}. PET with fluorine-18 fluorodeoxyglucose (FDG) provides information on tissue glucose metabolism, and CT provides detailed anatomical information~\citep{gambhir2002molecular}. The complementary information from these two modalities is essential for the identification and characterization of malignant lesions. For example, increased FDG uptake can occur in both malignant lesions and normal tissues, and the corresponding anatomical structures on CT help distinguish pathological from physiological uptake~\citep{shreve1999pitfalls,cook2004pitfalls}. The ability to integrate anatomical and metabolic information is therefore central to PET/CT image interpretation. With the increasing availability of large-scale PET/CT datasets~\citep{gatidis2022fdg}, there has been growing interest in developing multimodal representation learning methods that capture this complementary information and support a broad range of downstream clinical tasks.

Self-supervised learning provides an effective approach to learning generalizable image representations from large collections of unlabeled medical images~\citep{vincent2008denoising,he2022mae,zhou2021modelsgenesis}. Most existing self-supervised PET/CT pretraining methods are based on the reconstruction of masked or corrupted images. During pretraining, portions of the original PET and CT images are randomly masked or corrupted, and a neural network is trained to recover the original image content~\citep{liu2026openptct}. To exploit the complementary information between the two modalities, several studies have used features extracted from one modality to guide the recovery of missing image content in the other~\citep{oh2025fratmae,biswas2026mustpet}. Other studies have combined unimodal reconstruction with cross-modal image translation to learn both modality-specific features and intermodal relationships~\citep{bhattacharya2026loremim}. Additional strategies include modality-guided masking~\citep{liang2026dpdnet} and alignment of PET and CT feature distributions by optimal transport~\citep{huang2025c2maot}. For breast cancer segmentation, masked 3D patch reconstruction has also been used to align PET and CT features in a shared latent space~\citep{huang2026anatomy}. In reconstruction-based approaches, anatomical--metabolic correspondence is generally learned indirectly through image recovery. SDF-HOLO uses anatomical masks to align image voxels with clinical text in addition to modeling interactions between PET and CT features~\citep{chen2026sdfholo}.

Cross-modal contrastive learning offers a direct approach to learning the correspondence between different modalities. During contrastive learning, the similarity between feature representations of paired observations is maximized relative to that of unpaired observations, encouraging the extraction of features shared across modalities~\citep{oord2018cpc,chen2020simclr,tian2020cmc}. In medical imaging, this approach has been applied to align CT images with radiology reports and PET images with textual information on radiotracers and patient characteristics~\citep{hamamci2026ctclip,oh2025fratmae}. PET/CT provides a particularly natural setting for cross-modal contrastive learning. CT provides information on tissue attenuation, whereas PET reflects the spatial distribution of radiotracer activity. Although tissue attenuation and radiotracer uptake represent distinct physical and biological properties, their spatial distributions are closely associated with the underlying anatomical structures. PET and CT images share anatomical information while retaining modality-specific information on tissue composition and metabolic activity. The spatial correspondence between the two modalities provided by hybrid PET/CT acquisition~\citep{beyer2000petct} further enables these anatomical--metabolic relationships to be learned directly from paired images without additional clinical reports or manual annotations. Despite this inherent advantage, direct contrastive alignment between PET and CT images has rarely been incorporated into self-supervised pretraining for general-purpose PET/CT representation learning. Furthermore, the emphasis of contrastive learning on shared features raises an important consideration regarding the preservation of modality-specific information. For example, the identification of physiological uptake relies heavily on anatomical context, whereas the detection of small lesions requires sensitivity to subtle local variations in tracer uptake due to the partial-volume effect~\citep{soret2007pve}. These distinct requirements warrant a systematic investigation of the additional value of anatomical--metabolic alignment in reconstruction-based pretraining and the complementary roles of the two objectives in PET/CT representation learning.

In this study, anatomical--metabolic alignment was introduced as an additional pretraining objective for self-supervised PET/CT representation learning. We hypothesized that incorporating anatomical--metabolic alignment into reconstruction-based pretraining would improve the differentiation of physiological and pathological FDG uptake, thereby reducing false-positive predictions without compromising lesion detection. To test this hypothesis, a Paired Denoising--Contrastive Autoencoder (\modelname{}) was developed to jointly optimize modality-specific denoising reconstruction and cross-modal contrastive alignment using a shared encoder. The model was pretrained on FDG PET/CT images from 2,320 patients and compared with reconstruction-only and alignment-only pretraining under otherwise identical conditions. All pretrained encoders were frozen during downstream evaluation to isolate the effects of the pretraining objectives on the learned representations. Whole-body lesion segmentation was selected as the primary evaluation task. False-positive predictions were analyzed according to anatomical location, and lesion detection performance was assessed across different lesion sizes and FDG uptake levels. Three additional downstream tasks, including CT-to-PET synthesis, lesion localization, and Ki-67 classification, were evaluated to assess the contribution of anatomical--metabolic alignment across a broader range of PET/CT applications.

\section{Methods}
\label{sec:methods}

\subsection{Study design and datasets}
\label{sec:study-design}

Three self-supervised pretraining strategies were evaluated with a common encoder architecture and the same pretraining data. The proposed \modelname{} combined modality-specific denoising reconstruction with anatomical--metabolic alignment. Two further configurations were obtained by removing the alignment objective (reconstruction-only pretraining) or the reconstruction objective (alignment-only pretraining). The pretrained encoders were then frozen and evaluated on four downstream tasks (i.e., whole-body lesion segmentation, CT-to-PET synthesis, lesion localization, and Ki-67 classification). The datasets and their use are summarized in \cref{tab:design}.

\begin{table}[H]
\centering
\caption{Study design. Whole-body lesion segmentation was the primary evaluation task, and three additional downstream tasks were evaluated. The three pretraining strategies (i.e., reconstruction-only, alignment-only, and \modelname{}) and the listed reference models were evaluated on the same test sets. Sample sizes denote patients in the test set or, for Ki-67 classification, in the cross-validation cohort. FPV, false-positive volume; FNV, false-negative volume; SSIM, structural similarity index; PSNR, peak signal-to-noise ratio; MSE, mean squared error; AP, average precision; AUROC, area under the receiver operating characteristic curve; AUPRC, area under the precision--recall curve.}
\label{tab:design}
\small
\setlength{\tabcolsep}{4pt}
\begin{tabularx}{\linewidth}{@{}>{\raggedright\arraybackslash}p{0.2\linewidth} >{\raggedright\arraybackslash}p{0.27\linewidth} >{\raggedright\arraybackslash}X >{\raggedright\arraybackslash}p{0.2\linewidth}@{}}
\toprule
Task & Dataset (test patients) & Reference models & Metrics \\
\midrule
\multicolumn{4}{@{}l}{\textit{Primary evaluation task}} \\
Lesion segmentation & Public FDG (180; 96 positive) & ImageNet frozen and Scratch & FPV, FNV, Dice, lesion detection rate \\
\addlinespace
\multicolumn{4}{@{}l}{\textit{Additional downstream tasks}} \\
CT-to-PET synthesis & Public FDG (180) & ImageNet frozen and Scratch & SSIM, PSNR, MSE \\
Lesion localization & DX (20) & ImageNet frozen and Scratch & AP$_{50}$, AP$_{50:95}$ \\
Ki-67 classification & Institutional FDG (179; five-fold CV) & ImageNet frozen and radiomics alone & AUROC, AUPRC \\
\bottomrule
\end{tabularx}
\end{table}

The institutional cohort included patients who underwent FDG PET/CT at the First People's Hospital of Kunshan between January 2021 and April 2025. Of the 3,333 patients initially identified, 19 were excluded after image-quality and geometric screening, and 3,314 patients were included. All scans were acquired on a United Imaging Healthcare uMI~780 PET/CT scanner, and the acquisition parameters are summarized in Supplementary Table~S1. The included patients were partitioned at the patient level into a pretraining set ($n=2{,}320$), a pretraining-validation set ($n=331$), and a pretraining holdout cohort ($n=663$). All patients with available Ki-67 measurements were assigned to the pretraining holdout cohort before the remaining patients were randomly allocated. The 179 holdout patients with Ki-67 measurements formed the cross-validation cohort for Ki-67 classification, and all 663 holdout patients formed an additional test cohort for CT-to-PET synthesis.

Two public datasets from The Cancer Imaging Archive were used for external downstream evaluation.
\begin{enumerate}[leftmargin=1.5em]
    \item \textbf{FDG-PET-CT-Lesions}~\citep{gatidis2022fdg,gatidis2022fdgdata} contains 1,014 whole-body FDG PET/CT examinations from 900 patients with malignant disease (i.e., lymphoma, melanoma, or non-small-cell lung cancer) and lesion-negative controls. One examination was retained per patient, and the 900 patients were partitioned at the patient level into training, validation, and test sets of 648, 72, and 180 patients, respectively. The test set contained 96 lesion-positive and 84 lesion-negative patients.
    \item \textbf{Lung-PET-CT-Dx}~\citep{li2020lungdx} (hereafter DX) comprises 355 lung cancer subjects with CT lesion bounding-box annotations, of whom 101 patients have paired CT and PET scans. These 101 patients were partitioned at the patient level into 71 training, 10 validation, and 20 test patients for both CT-to-PET synthesis and lesion localization.
\end{enumerate}

\subsection{Image preprocessing}
\label{sec:preprocessing}

PET volumes were resampled onto the corresponding CT grid according to the DICOM spatial metadata (i.e., origin, orientation, and voxel spacing) by trilinear interpolation, and voxels outside the PET field of view were set to zero. No additional rigid or deformable registration was performed. All volumes were then resampled to a $512\times512$ in-plane matrix with a nominal voxel spacing of $1.367\times1.367\times1.5$~mm, with centered in-plane cropping or padding where required. Trilinear interpolation was used for intensity images, and nearest-neighbor interpolation was used for segmentation labels. PET intensities were converted to body-weight-normalized standardized uptake values (SUVs). Binary body and whole-lung masks were generated directly on the target CT grid using TotalSegmentator~\citep{wasserthal2023totalsegmentator}. The body masks were applied to both modalities, and the whole-lung masks were used for patient-level analysis.

Fixed intensity transformations were used instead of per-volume rescaling so that intensities remained comparable across patients and cohorts. CT attenuation $h$ (in Hounsfield units) and PET uptake $s$ (in SUV) were mapped to $[0,1]$ as
\begin{align}
  x_{\mathrm{CT}} &= \frac{\operatorname{clip}(h,-1024,3071)+1024}{4095},\\
  x_{\mathrm{PET}} &= \frac{\log(1+\operatorname{clip}(s,0,30))}{\log(31)}.
\end{align}
For each axial index $k$, the central slice and its two adjacent slices were stacked along the channel dimension to form the 2.5D input
\begin{equation}
X_k^m=\left[x_{k-1}^m,\,x_k^m,\,x_{k+1}^m\right]\in\mathbb{R}^{3\times512\times512},
\qquad m\in\{\mathrm{CT},\mathrm{PET}\},
\end{equation}
with nearest-slice replication at volume boundaries.

\subsection{Paired Denoising--Contrastive Autoencoder}
\label{sec:padca}

\subsubsection{Network architecture}
\label{sec:architecture}

\begin{figure}[H]
  \centering
  \includegraphics[width=\linewidth,height=0.68\textheight,keepaspectratio]{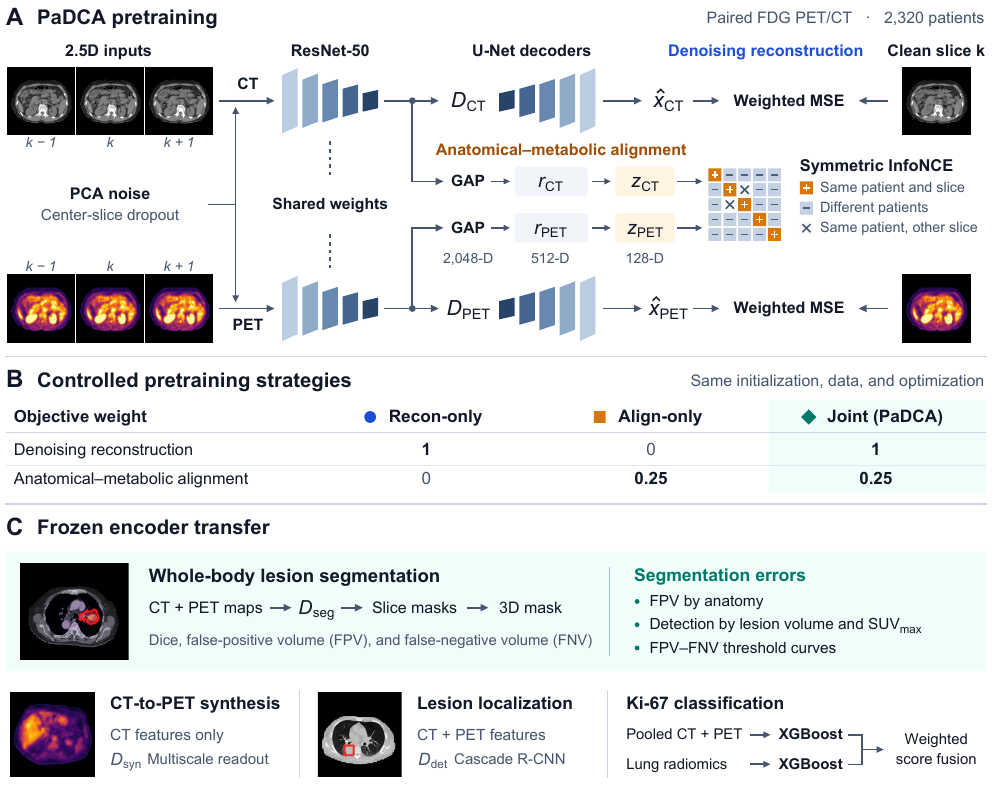}
  \caption{Overview of \modelname{} and its evaluation.
  (A)~A shared ResNet-50 encodes paired CT and PET triplets separately for modality-specific denoising and anatomical--metabolic alignment.
  (B)~Reconstruction-only, alignment-only, and joint pretraining differ in the weights assigned to the two objectives.
  (C)~Each epoch-10 encoder is frozen for whole-body lesion segmentation (primary task), CT-to-PET synthesis, lesion localization, and Ki-67 classification. False positives are analyzed by anatomical site and lesion detection by volume and FDG uptake. Measured PET in~(A) and synthetic PET in~(C) share a 0--3 SUV display window.}
  \label{fig:architecture}
\end{figure}

As shown in \cref{fig:architecture}A, \modelname{} consisted of three components (i.e., a weight-shared encoder, two modality-specific reconstruction decoders, and a global representation branch). The spatial features of each modality were used for denoising reconstruction, whereas the global representations were used for anatomical--metabolic alignment.

An ImageNet-initialized ResNet-50~\citep{he2016resnet} was adopted as the shared encoder to accommodate the $512\times512$ input matrix at a manageable computational cost and to facilitate comparison with ImageNet pretraining. CT and PET triplets were passed separately through the same convolutional and batch-normalization (BN) layers. During pretraining, each forward pass normalized with the minibatch statistics of the current modality, while a single shared set of BN affine parameters and running statistics was updated. The encoder produced five feature levels with downsampling factors from 2 to 32, and the deepest level contained 2,048 channels. Because each modality was encoded separately, the pretrained encoder could also be applied to a single modality (e.g., CT for CT-to-PET synthesis).

Two independently parameterized U-Net-style decoders~\citep{ronneberger2015unet} reconstructed the CT and PET central slices from their respective feature hierarchies. Each decoder upsampled the deepest feature map through transposed convolutions with skip connections from the four shallower encoder levels, and a final $1\times1$ convolution followed by a sigmoid activation produced a $512\times512$ prediction.

In the representation branch, global average pooling (GAP) was applied to the deepest feature map $F_{\mathrm{deep}}^m$. The pooled 2,048-dimensional vector was passed through a shared representation head $R$ ($2048\rightarrow1024\rightarrow512$, ReLU) and a shared projection head $P$ ($512\rightarrow512\rightarrow128$):
\begin{equation}
r^m=R\!\left(\operatorname{GAP}(F_{\mathrm{deep}}^m)\right),
\qquad
z^m=\frac{P(r^m)}{\|P(r^m)\|_2}.
\end{equation}
The normalized vector $z^m$ was used only for the alignment objective, and the 512-dimensional vector $r^m$ served as the global representation for patient-level analysis. Because $R$ and $P$ were trained only through alignment, the 2,048-dimensional GAP vector served as the global representation of the reconstruction-only encoder.

\subsubsection{Denoising reconstruction}
\label{sec:reconstruction}

For each modality, denoising reconstruction recovered the clean central slice from a corrupted 2.5D input. Following latent-space denoising pretraining~\citep{chen2025ldae}, the corruption was applied in a patch subspace so that the resulting noise was spatially correlated rather than independent across pixels. A single 128-component principal component analysis (PCA) basis without whitening was fitted to 5,000 randomly sampled $64\times64$ patches from CT and PET slices in the pretraining set, and this basis explained 98.92\% of the patch variance. During training, each $512\times512$ input channel was partitioned into an $8\times8$ grid of non-overlapping $64\times64$ patches, and each patch was projected onto the PCA basis. The PCA coefficients were perturbed with zero-mean Gaussian noise ($\sigma=0.1$) sampled independently for CT and PET, and the perturbed patches were transformed back to image space. The central-slice channels of each paired triplet were then set to zero simultaneously with a probability of 0.3, so that the encoder had to recover the central slice from adjacent-slice context. For each modality, the reconstruction $\hat{x}^m$ was compared with the clean central slice $x^m$ through a foreground-weighted mean squared error (MSE):
\begin{equation}
\label{eq:reconstruction-loss}
\mathcal{L}^{m}_{\mathrm{rec}}=
\frac{\sum_u M_u^m(\hat{x}^{m}_u-x^{m}_u)^2}{\sum_u M_u^m}
+\lambda_{\mathrm{bg}}
\frac{\sum_u(1-M_u^m)(\hat{x}^{m}_u-x^{m}_u)^2}{\sum_u(1-M_u^m)},
\end{equation}
where $M_u^m=\mathbf{1}[x_u^m>0]$ selects pixels with nonzero target intensity and $\lambda_{\mathrm{bg}}=0.05$ down-weights the remaining pixels.

\subsubsection{Anatomical--metabolic alignment}
\label{sec:alignment}

Anatomical--metabolic alignment was implemented by slice-level contrastive learning between paired PET and CT images. For each CT slice, the PET slice from the same patient and axial position was defined as the positive sample, whereas PET slices from other patients in the minibatch were treated as negative samples. The alignment loss was a symmetric InfoNCE loss~\citep{oord2018cpc,chen2020simclr,tian2020cmc}. For a minibatch of $B$ paired slices, the CT-to-PET loss was
\begin{equation}
\label{eq:contrastive-loss}
\mathcal{L}_{\mathrm{CT}\rightarrow\mathrm{PET}}
=-\frac{1}{B}\sum_{i=1}^{B}\log
\frac{\exp\!\left[(z_i^{\mathrm{CT}})^\top z_i^{\mathrm{PET}}/\tau\right]}
{\displaystyle\sum_{j\in\mathcal{A}_i}\exp\!\left[(z_i^{\mathrm{CT}})^\top z_j^{\mathrm{PET}}/\tau\right]},
\end{equation}
with temperature $\tau=0.07$. The set $\mathcal{A}_i$ contained the positive match and the negative samples, and other slices from the same patient were excluded from $\mathcal{A}_i$ because minibatches ($B=16$) were shuffled at the slice level. The PET-to-CT loss was defined analogously, and the two directions were averaged as
\begin{equation}
\label{eq:symmetric-contrastive-loss}
\mathcal{L}_{\mathrm{align}}
=\frac{1}{2}\left(
\mathcal{L}_{\mathrm{CT}\rightarrow\mathrm{PET}}
+\mathcal{L}_{\mathrm{PET}\rightarrow\mathrm{CT}}
\right).
\end{equation}

\subsubsection{Pretraining configurations and implementation}
\label{sec:pretraining}

The total pretraining loss was
\begin{equation}
\label{eq:pretraining-loss}
\mathcal{L}=w_{\mathrm{rec}}\cdot\frac{1}{2}\left(\mathcal{L}^{\mathrm{CT}}_{\mathrm{rec}}+\mathcal{L}^{\mathrm{PET}}_{\mathrm{rec}}\right)+w_{\mathrm{align}}\mathcal{L}_{\mathrm{align}},
\end{equation}
where \modelname{} used both objectives with $(w_{\mathrm{rec}}, w_{\mathrm{align}})=(1,0.25)$. The reconstruction-only comparison removed the alignment objective with weights $(1,0)$, and the alignment-only ablation removed the reconstruction objective with weights $(0,0.25)$.

All three strategies used the same initialization, pretraining split, input perturbations, and optimization settings. Optimization used AdamW (base learning rate $10^{-4}$, weight decay $10^{-5}$, minibatch size 16) with a five-epoch linear warm-up, cosine decay, automatic mixed precision, and gradient-norm clipping at 1.0 on a single NVIDIA L20 GPU. The validation losses of \modelname{} plateaued by epoch 10, and the checkpoint was selected at this epoch. The epoch-10 encoder was used for all three strategies, and its convergence and computational cost are described in Supplementary Section~S2.

\subsection{Downstream evaluation}
\label{sec:downstream}

\subsubsection{Evaluation framework and reference models}
\label{sec:evaluation-framework}

All pretrained encoders were evaluated by frozen transfer. The weights and BN statistics of the pretrained encoders were kept fixed during downstream evaluation, and only the task-specific prediction modules were optimized on the corresponding training sets. The same downstream tasks and test sets were used for the following reference models:
\begin{enumerate}[leftmargin=1.5em]
    \item \textbf{ImageNet frozen:} an ImageNet-pretrained ResNet-50 with frozen weights, matched to the \modelname{} encoder in architecture.
    \item \textbf{Scratch:} a ResNet-50 trained end to end from random initialization together with the downstream module. It was used as the supervised baseline for lesion segmentation, CT-to-PET synthesis, and lesion localization.
    \item \textbf{Radiomics alone:} the classifier based on whole-lung radiomic features, used as the reference model for Ki-67 classification.
\end{enumerate}
A frozen 3D PET/CT foundation model pretrained by masked reconstruction of concatenated PET/CT volumes (MAE-Concat-PET/CT)~\citep{liu2026openptct} was additionally evaluated for Ki-67 classification, and its results are reported in Supplementary Section~S5.

\subsubsection{Whole-body lesion segmentation}
\label{sec:task-lesion}

Lesion segmentation was evaluated on the FDG-PET-CT-Lesions dataset with voxel-level annotations. Paired CT and PET triplets were encoded by the shared encoder, and the two feature maps were concatenated and fused by convolution at each level. A 2D U-Net-style decoder then predicted the lesion mask of the central slice. Models were trained with a binary cross-entropy loss (positive-class weight 5) plus a soft Dice loss, using FP32 AdamW (learning rate and weight decay $10^{-4}$, batch size 2, cosine decay) for up to 50 epochs with an early-stopping patience of 10 epochs. The checkpoint with the highest mean whole-volume Dice over lesion-positive validation patients was selected. At inference, slice predictions were thresholded at 0.5 and reassembled into 3D volumes. In addition to Dice, segmentation errors were characterized by the false-positive volume (FPV) and the false-negative volume (FNV) following the autoPET challenge~\citep{gatidis2024autopet}. The predicted mask $\hat{Y}$ and the reference mask $Y$ were decomposed into 18-connected components $\{\hat{Y}_j\}$ and $\{Y_i\}$, and
\begin{equation}
\label{eq:fpv-fnv}
\mathrm{FPV}=v\sum_{j}|\hat{Y}_j|\,\mathbf{1}\!\left[\hat{Y}_j\cap Y=\varnothing\right],
\qquad
\mathrm{FNV}=v\sum_{i}|Y_i|\,\mathbf{1}\!\left[Y_i\cap\hat{Y}=\varnothing\right],
\end{equation}
where $|\cdot|$ denotes the number of voxels and $v$ is the voxel volume in milliliters. FPV is the volume of predicted lesions that do not overlap any reference lesion, and FNV is the volume of reference lesions that are entirely missed. Dice and FNV were summarized over the 96 lesion-positive test patients, and FPV over all 180 test patients. Dice was also stratified by total reference lesion volume ($<1$~mL, $1$ to $<10$~mL, and $\ge10$~mL).

\subsubsection{Analysis of segmentation errors}
\label{sec:error-analysis}

The selected segmentation models of the three pretraining strategies were re-applied to the test set with deterministic inference to generate the prediction masks for the error analysis. Each false-positive component was assigned to one of six anatomical groups (i.e., brain, myocardium, kidney and bladder, abdominal organs, bone and marrow, and other tissues) according to the organ label covering most of its voxels in a TotalSegmentator segmentation of the CT (version 2.13.0, 1.5-mm total task)~\citep{wasserthal2023totalsegmentator}. The abdominal group included the liver, spleen, and gastrointestinal tract, and the organ labels of all groups are listed in Supplementary Table~S12. Components without any overlapping organ label were assigned within a 2-voxel neighborhood, and components without a neighboring organ label were assigned to other tissues. Assignment by exact overlap only was performed as a sensitivity analysis.

A reference lesion component was considered detected if at least one predicted voxel overlapped it, consistent with the definition of FNV. Detection rates were stratified by lesion volume ($<0.5$, $0.5$ to $<1$, $1$ to $<5$, $5$ to $<10$, and $\ge10$~mL) and by lesion SUV$_{\max}$ ($<3$, $3$ to $<5$, $5$ to $<10$, and $\ge10$) measured on the unclipped SUV image.

Threshold sensitivity was analyzed on the probability maps from the deterministic inference. The probability threshold was varied from 0.01 to 0.99 in steps of 0.0001, and FPV, FNV, and the lesion detection rate were calculated at each threshold. FPV was compared between \modelname{} and reconstruction-only pretraining at a matched lesion detection rate (i.e., the detection rate of \modelname{} at a threshold of 0.5). FNV was compared between \modelname{} and alignment-only pretraining at a matched FPV of 8~mL by linear interpolation within the FPV range shared by the two strategies.

Representative cases were selected by fixed rules. For false-positive predictions, the two patients with the largest FPV reduction from reconstruction-only pretraining to \modelname{} were shown. For lesion detection, the patient with the largest FNV reduction from alignment-only pretraining to \modelname{} was shown among patients with a reference lesion that was missed by alignment-only pretraining, detected by \modelname{}, and either smaller than 5~mL or with SUV$_{\max}$ below 5.

\subsubsection{Additional downstream tasks}
\label{sec:task-additional}

\paragraph{CT-to-PET synthesis}
\label{sec:task-synthesis}
CT-to-PET synthesis evaluated whether the information in the pretrained CT representations could be used to estimate the distribution of FDG uptake. A lightweight readout was trained on the frozen CT features. Each of the five encoder feature maps was projected to one channel by a $1\times1$ convolution and bilinearly upsampled to $512\times512$, and the five maps were summed with a scaling factor of $1/\sqrt{5}$ and passed through a sigmoid to predict the central PET slice. This readout contained 3,909 trainable parameters, whereas Scratch trained the 23.5M-parameter encoder jointly with the readout. All models were trained for 12 epochs to minimize the MSE with FP32 AdamW (batch size 8, weight decay $10^{-4}$, gradient clipping at 1.0). For the frozen-encoder models, the learning rate was decayed from $10^{-3}$ to $10^{-4}$ with a cosine schedule, and Scratch used a peak learning rate of $10^{-4}$ that decayed to $10^{-5}$ after a 1,000-step warm-up. The checkpoint with the lowest validation MSE was selected. The structural similarity index (SSIM)~\citep{wang2004ssim}, the peak signal-to-noise ratio (PSNR), and the MSE were computed per slice over the full image in the transformed SUV space, averaged across slices within each patient, and then summarized across patients. CT-to-PET synthesis of the \modelname{} encoder and the reference models was additionally evaluated in the institutional and DX test cohorts.

\paragraph{Lesion localization}
\label{sec:task-localization}
Lesion localization was evaluated on the DX dataset with bounding-box annotations. When annotations from adjacent CT slices mapped to the same target on one aligned DX slice, one representative box was retained, and distinct targets on the same slice were kept separate. Training and model selection used lesion-positive slices, with 1,854 training slices, 249 validation slices, and 509 test slices. At each encoder level, the CT and PET feature maps were refined by trainable bottleneck residual blocks, and a spatially gated PET residual branch supplemented the CT pathway. The fused features were passed to a P1--P5 feature pyramid~\citep{lin2017fpn}, a region proposal network, and a three-stage Cascade R-CNN head~\citep{ren2015fasterrcnn,cai2018cascade} with intersection-over-union (IoU) thresholds of 0.5, 0.6, and 0.7 and stage loss weights of 1.0, 0.5, and 0.25. Models were trained with FP32 SGD (learning rate 0.0025, momentum 0.9, weight decay 0.0005, batch size 4) for up to 30 epochs. The learning rate was reduced tenfold after epochs 10 and 20, and early stopping used a patience of 10 epochs. Performance was measured by the COCO average precision (AP)~\citep{lin2014coco} at an IoU threshold of 0.5 (AP$_{50}$) and averaged over IoU thresholds from 0.5 to 0.95 (AP$_{50:95}$). The checkpoint with the highest validation AP$_{50:95}$ was selected.

\paragraph{Ki-67 classification}
\label{sec:task-ki67}
Ki-67 classification was performed in the 179-patient cross-validation cohort (Supplementary Table~S2), with Ki-67 dichotomized at 10\% into high expression ($n=127$) and low expression ($n=52$). For each encoder, the slice-level global representations of CT and PET (\cref{sec:architecture}) were averaged over the lung-containing slices without lesion cropping, and the two modality vectors were combined by feature fusion. One XGBoost classifier~\citep{chen2016xgboost} was fitted to the fused deep features and another to whole-lung radiomic features extracted with PyRadiomics~\citep{vangriethuysen2017pyradiomics}, and their predicted probabilities were combined by a weighted average in which a deep-feature weight of zero corresponds to radiomics alone. All models were evaluated on identical stratified five-fold patient partitions. The feature fusion, the dimensionality reduction, and the fusion weight were selected by inner three-fold cross-validation within each training fold, and performance was reported as the five-fold mean $\pm$ SD of the area under the receiver operating characteristic curve (AUROC) and the area under the precision--recall curve (AUPRC). The feature definitions, classifier settings, and sensitivity analyses are described in Supplementary Sections~S3 and S5.

\subsection{Statistical analysis}
\label{sec:statistical-analysis}

The contribution of anatomical--metabolic alignment was quantified by the difference in downstream performance between \modelname{} and reconstruction-only pretraining, and the contribution of denoising reconstruction was quantified by the difference between \modelname{} and alignment-only pretraining. For a downstream metric $P$, these differences were defined as $\Delta_{\mathrm{align}}=P_{\mathrm{PaDCA}}-P_{\mathrm{rec}}$ and $\Delta_{\mathrm{rec}}=P_{\mathrm{PaDCA}}-P_{\mathrm{align}}$.

Statistical comparisons were performed on paired predictions, with patients as the resampling unit for bootstrap and permutation analyses. Metrics defined for each patient (i.e., synthesis metrics, Dice, FPV, and FNV) were analyzed with paired bootstrap confidence intervals (CIs; 10,000 resamples) and two-sided paired sign-flip permutation tests (100,000 permutations). Metrics computed from the predictions of many patients together (i.e., AP, AUROC, and AUPRC) were recomputed in each paired bootstrap resample, and $p$-values were obtained from the centered bootstrap distribution. Localization used 20,000 resamples of the 20 test patients with all of their slices. Ki-67 classification used 100,000 resamples stratified by fold and class, with metrics recomputed within each fold and averaged across folds.

Each of the 10 metrics was compared across the three pairs of pretraining strategies, and the resulting 30 $p$-values were adjusted together with the Holm method. Comparisons between \modelname{} and the reference models were tested without multiplicity adjustment for localization AP, segmentation Dice against Scratch, and Ki-67 AUROC and AUPRC against radiomics alone. The remaining comparisons with the reference models and the analysis of segmentation errors (\cref{sec:error-analysis}) were reported descriptively. All CIs are per-comparison intervals.

\section{Results}
\label{sec:results}

\subsection{False-positive volume and anatomical distribution}
\label{sec:results-fp}

\begin{figure}[H]
\centering
\includegraphics[width=\linewidth,height=0.75\textheight,keepaspectratio]{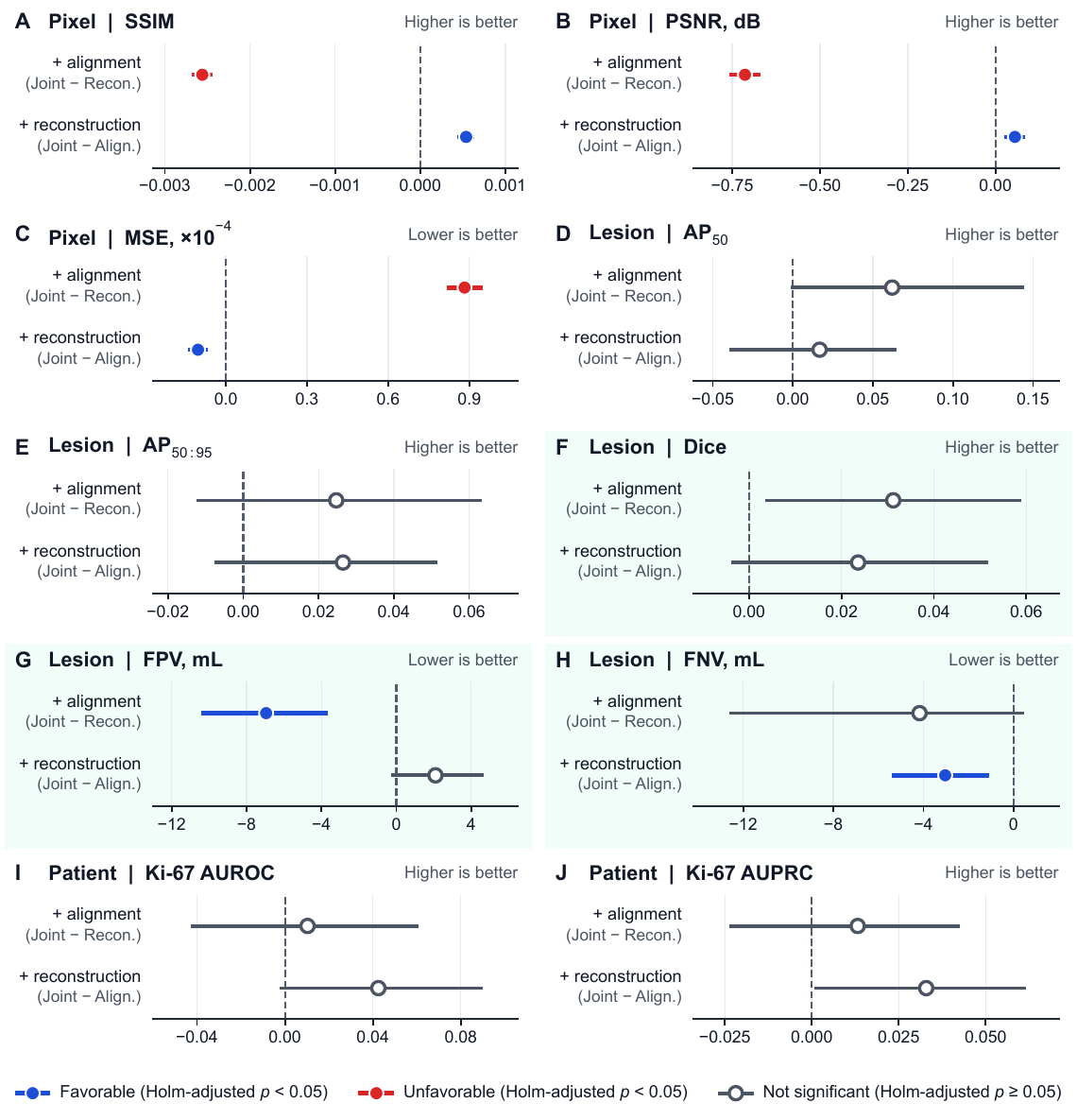}
\caption{Effects of adding anatomical--metabolic alignment ($\Delta_{\mathrm{align}}$, \modelname{} minus reconstruction-only) and adding denoising reconstruction ($\Delta_{\mathrm{rec}}$, \modelname{} minus alignment-only) across the four downstream tasks. Points show patient-level paired differences, and bars show per-comparison 95\% bootstrap CIs. Filled blue and red circles denote significant favorable and unfavorable differences, respectively (Holm-adjusted $p<0.05$ across all 30 comparisons). Open slate circles denote nonsignificant differences (adjusted $p\geq0.05$). For MSE, FPV, and FNV, negative differences indicate improvement.}
\label{fig:objective-forest}
\end{figure}

The mean FPV across the 180 test patients decreased from 15.59~mL with reconstruction-only pretraining to 8.63~mL with \modelname{}, a relative reduction of 44.6\% (mean difference, $-6.95$~mL; 95\% CI, $-10.41$ to $-3.67$~mL; Holm-adjusted $p<0.001$) (\cref{tab:objectives,fig:objective-forest}). The number of false-positive components decreased from 1,045 with reconstruction-only pretraining to 764 with \modelname{}, and their mean volume decreased from 2.68 to 2.04~mL. Alignment-only pretraining yielded the lowest mean FPV among the three pretraining strategies (6.54~mL), and this value was also significantly lower than that of reconstruction-only pretraining (Supplementary Table~S4). The five patients with the largest reductions accounted for 45\% of the total reduction from reconstruction-only pretraining to \modelname{}.

\begin{table}[H]
\centering
\caption{Downstream performance of the three pretraining strategies and the reference models. Values are means. $\Delta_{\mathrm{align}}$ is the \modelname{} minus reconstruction-only difference, and $\Delta_{\mathrm{rec}}$ is the \modelname{} minus alignment-only difference, each with its patient-level paired 95\% CI without multiplicity adjustment. Bold marks Holm-adjusted $p<0.05$ across all 30 comparisons among the pretraining strategies. For Ki-67 classification, all deep features were combined with whole-lung radiomics. Lower MSE, FPV, and FNV are better. SDs are listed in Supplementary Tables~S3 and S5--S9, and all comparisons among the pretraining strategies with raw and adjusted $p$-values are listed in Supplementary Table~S4.}
\label{tab:objectives}
\footnotesize
\setlength{\tabcolsep}{3.5pt}
\begin{tabular}{@{}l c c c c c c c@{}}
\toprule
 & \multicolumn{3}{c}{Pretraining strategies} & \multicolumn{2}{c}{Reference models} & \multicolumn{2}{c}{Effects of objectives} \\
\cmidrule(lr){2-4}\cmidrule(lr){5-6}\cmidrule(l){7-8}
Metric & Recon.-only & Align.-only & \modelname{} & \begin{tabular}[b]{@{}c@{}}ImageNet\\frozen\end{tabular} & Scratch$^{a}$ & \begin{tabular}[b]{@{}c@{}}$\Delta_{\mathrm{align}}$\\(adding alignment)\end{tabular} & \begin{tabular}[b]{@{}c@{}}$\Delta_{\mathrm{rec}}$\\(adding reconstruction)\end{tabular} \\
\midrule
\multicolumn{8}{@{}l}{\textit{Lesion segmentation: public FDG ($n=96$ positive, $n=180$ all)}} \\
FPV (mL) & 15.59 & 6.54 & 8.63 & 8.51 & 5.41 & \dci{$\mathbf{-6.95}$}{$-10.41$}{$-3.67$} & \dci{$+2.09$}{$-0.29$}{$4.66$} \\
FNV (mL) & 11.21 & 10.07 & 7.03 & 3.68 & 14.43 & \dci{$-4.17$}{$-12.63$}{$0.48$} & \dci{$\mathbf{-3.04}$}{$-5.39$}{$-1.10$} \\
Dice & 0.603 & 0.610 & 0.634 & 0.632 & 0.575 & \dci{$+0.031$}{$0.004$}{$0.059$} & \dci{$+0.024$}{$-0.004$}{$0.052$} \\
\addlinespace
\multicolumn{8}{@{}l}{\textit{CT-to-PET synthesis: public FDG ($n=180$)}} \\
SSIM & 0.948 & 0.945 & 0.945 & 0.913 & 0.961 & \dci{$\mathbf{-0.0026}$}{$-0.0027$}{$-0.0024$} & \dci{$\mathbf{+0.0005}$}{$0.0004$}{$0.0006$} \\
PSNR (dB) & 33.80 & 33.03 & 33.09 & 32.79 & 36.02 & \dci{$\mathbf{-0.71}$}{$-0.76$}{$-0.67$} & \dci{$\mathbf{+0.06}$}{$0.03$}{$0.08$} \\
MSE ($\times10^{-4}$) & 5.52 & 6.50 & 6.40 & 6.65 & 3.51 & \dci{$\mathbf{+0.88}$}{$0.82$}{$0.95$} & \dci{$\mathbf{-0.10}$}{$-0.14$}{$-0.07$} \\
\addlinespace
\multicolumn{8}{@{}l}{\textit{Lesion localization: DX ($n=20$)}} \\
AP$_{50}$ & 0.659 & 0.704 & 0.721 & 0.704 & 0.709 & \dci{$+0.062$}{$-0.001$}{$0.144$} & \dci{$+0.017$}{$-0.040$}{$0.065$} \\
AP$_{50:95}$ & 0.278 & 0.276 & 0.302 & 0.297 & 0.289 & \dci{$+0.025$}{$-0.012$}{$0.063$} & \dci{$+0.027$}{$-0.008$}{$0.052$} \\
\addlinespace
\multicolumn{8}{@{}l}{\textit{Ki-67 classification: institutional FDG ($n=179$, five-fold CV)}} \\
AUROC & 0.805 & 0.773 & 0.815 & 0.766 & 0.792 & \dci{$+0.010$}{$-0.043$}{$0.061$} & \dci{$+0.043$}{$-0.003$}{$0.090$} \\
AUPRC & 0.902 & 0.882 & 0.915 & 0.875 & 0.898 & \dci{$+0.013$}{$-0.024$}{$0.043$} & \dci{$+0.033$}{$0.001$}{$0.062$} \\
\bottomrule
\end{tabular}
\par\smallskip
\begin{minipage}{\linewidth}\footnotesize
$^{a}$Radiomics alone for Ki-67 classification.
\end{minipage}
\end{table}

\begin{figure}[H]
\centering
\includegraphics[width=\linewidth]{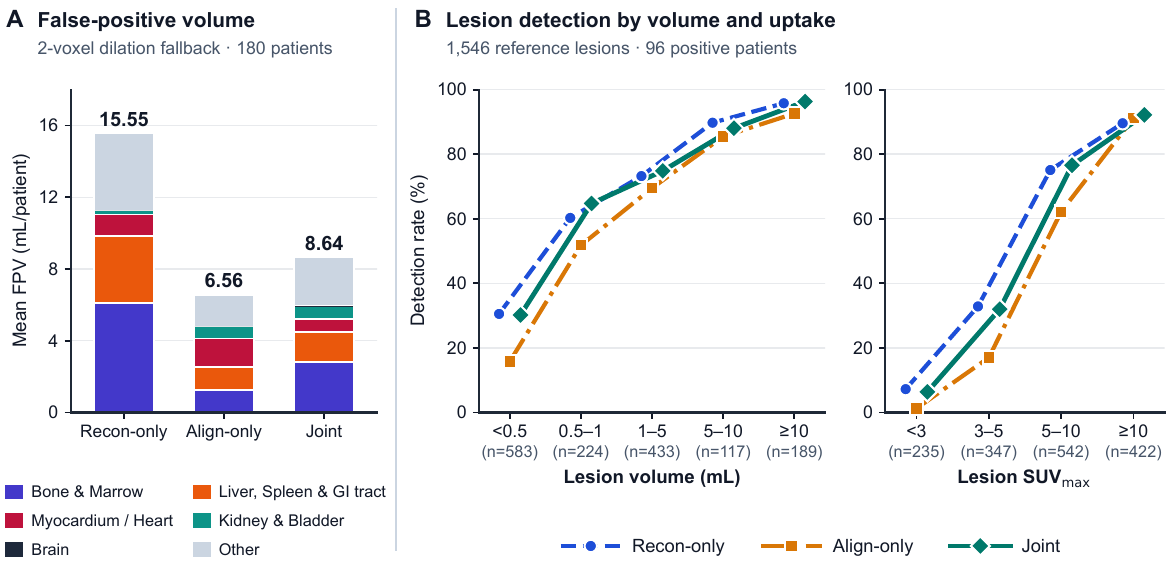}
\caption{Error analysis of lesion segmentation on the FDG-PET-CT-Lesions test set. (A) Mean FPV per patient ($n=180$) assigned to six anatomical groups by TotalSegmentator, with a 2-voxel neighborhood for components without direct organ overlap. (B) Detection rates of the 1,546 reference lesions in the 96 lesion-positive patients, stratified by lesion volume and SUV$_{\max}$. A lesion was considered detected if at least one predicted voxel overlapped it. Joint denotes \modelname{}.}
\label{fig:error-mechanism}
\end{figure}

The reduction in FPV was observed predominantly in bone and marrow and in the abdominal organs, and these two groups together accounted for 77\% of the total reduction (\cref{fig:error-mechanism}A). From reconstruction-only pretraining to \modelname{}, the mean FPV decreased from 6.12 to 2.83~mL in bone and marrow, from 3.72 to 1.67~mL in the abdominal organs, and from 1.20 to 0.72~mL in the myocardium, and it increased from 0.21 to 0.72~mL in the kidney and bladder. False positives in the brain were negligible for all three strategies. Assignment by exact overlap only gave the same distribution (Supplementary Table~S13 and Figure~S8).

\begin{figure}[H]
\centering
\includegraphics[width=\textwidth]{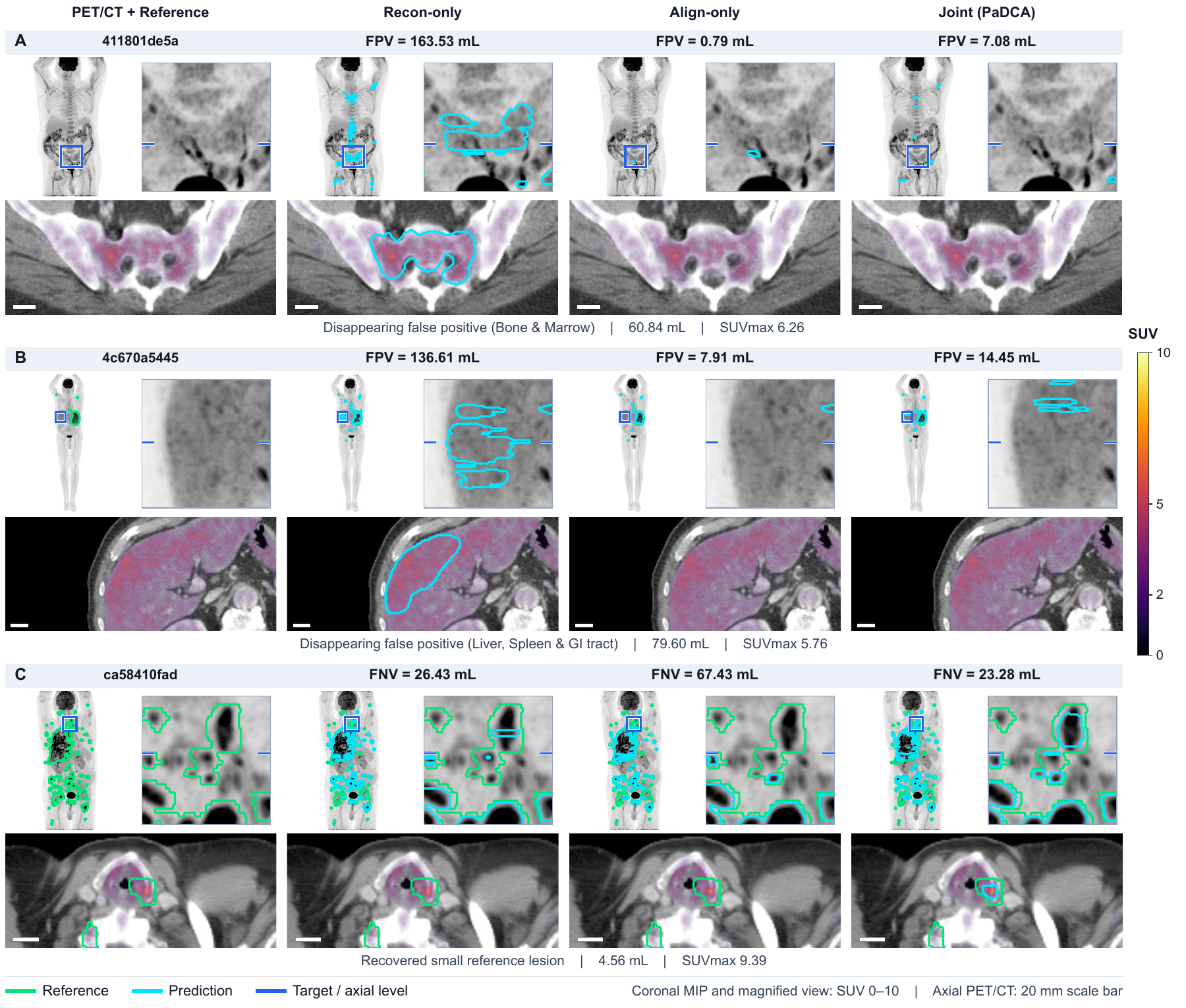}
\caption{Representative cases of the three pretraining strategies. Rows A and B show the two patients with the largest FPV reduction from reconstruction-only to \modelname{} (A, lesion-negative patient; B, lesion-positive patient). Row C shows the patient with the largest FNV reduction from alignment-only to \modelname{} among patients with a recovered lesion smaller than 5~mL or with SUV$_{\max}$ below 5. Each row shows coronal PET maximum intensity projections with reference (green) and predicted (cyan) contours and an axial PET/CT view at the level marked by the blue box. Values above each column are patient-level FPV (A and B) or FNV (C). The column labeled Joint (PaDCA) shows \modelname{}. Display windows: SUV 0--10 (PET) and $-160$ to $240$~HU (CT); scale bar, 20~mm.}
\label{fig:strategy-cases}
\end{figure}

In a lesion-negative patient, reconstruction-only pretraining predicted 163.5~mL of false-positive volume along the spine and sacrum, compared with 7.1~mL for \modelname{} and 0.8~mL for alignment-only pretraining (\cref{fig:strategy-cases}A). In a lesion-positive patient, reconstruction-only pretraining predicted a 79.6~mL false-positive region in the normal liver parenchyma, and this region was absent with the other two strategies (\cref{fig:strategy-cases}B).

\subsection{Lesion detection and false-negative volume}
\label{sec:results-fn}

Of the 1,546 reference lesions in the 96 lesion-positive patients, \modelname{} detected 60.2\% and reconstruction-only pretraining detected 59.3\% (\cref{fig:error-mechanism}B; Supplementary Table~S14). The detection rates of the two strategies were also similar for lesions smaller than 0.5~mL (30.2\% versus 30.5\%) and for lesions with SUV$_{\max}$ from 3 to less than 5 (32.0\% versus 32.9\%).

Alignment-only pretraining detected 50.7\% of the reference lesions, compared with 60.2\% for \modelname{}, and the lesions it missed were mainly small or of low uptake. \modelname{} and alignment-only pretraining detected 30.2\% and 15.8\% of lesions smaller than 0.5~mL and 32.0\% and 17.0\% of lesions with SUV$_{\max}$ from 3 to less than 5, respectively. All three strategies detected more than 89\% of lesions of at least 10~mL and of lesions with SUV$_{\max}$ of at least 10. In a representative patient, a 4.6~mL cervical lesion was detected by \modelname{} with a small overlapping region and missed by alignment-only pretraining (\cref{fig:strategy-cases}C).

The mean FNV was 7.03~mL for \modelname{}, 11.21~mL for reconstruction-only pretraining, and 10.07~mL for alignment-only pretraining (\cref{tab:objectives}). The difference between \modelname{} and alignment-only pretraining was significant (Holm-adjusted $p=0.031$), and the other FNV comparisons were not significant. Large lesions accounted for most of the FNV of reconstruction-only pretraining. Its 8 undetected lesions of at least 10~mL contained 620~mL, or 58\% of its missed volume, compared with 233~mL in 7 such lesions for \modelname{}. The mean Dice was 0.634, 0.603, and 0.610 for \modelname{}, reconstruction-only pretraining, and alignment-only pretraining, respectively, and no significant differences were observed after Holm adjustment.

\begin{figure}[H]
\centering
\includegraphics[width=\linewidth]{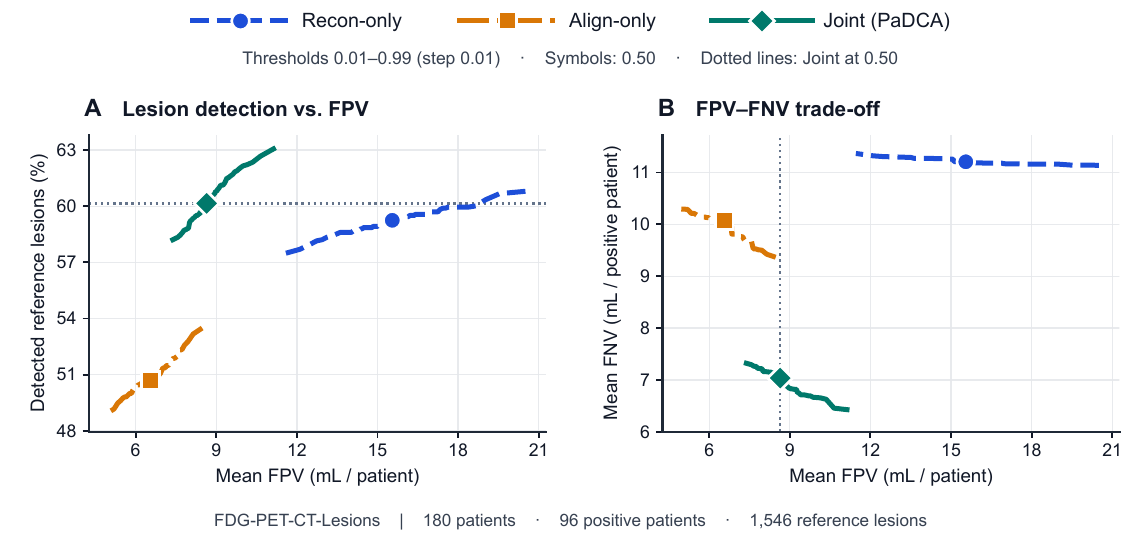}
\caption{Threshold sensitivity of lesion segmentation on the FDG-PET-CT-Lesions test set. (A) Detection rate of the 1,546 reference lesions versus mean FPV per patient ($n=180$). (B) Mean FNV per lesion-positive patient ($n=96$) versus mean FPV per patient. Curves show probability thresholds from 0.01 to 0.99 in steps of 0.01, and symbols mark the threshold of 0.5. Dotted lines mark \modelname{} at the threshold of 0.5. Joint (PaDCA) denotes \modelname{}.}
\label{fig:threshold-sensitivity}
\end{figure}

The differences in segmentation errors persisted across probability thresholds (\cref{fig:threshold-sensitivity}). At a matched lesion detection rate of 60.2\%, the mean FPV was 8.64~mL for \modelname{} and 18.86~mL for reconstruction-only pretraining, a relative reduction of 54.2\%. At a matched FPV of 8~mL, the mean FNV was 7.16~mL for \modelname{} and 9.49~mL for alignment-only pretraining, a relative reduction of 24.5\%. The curves of the three strategies remained separated over the evaluated threshold range.

\subsection{Additional downstream tasks}
\label{sec:results-other}

In CT-to-PET synthesis, reconstruction-only pretraining achieved the best performance on all three metrics (\cref{tab:objectives,fig:objective-forest}). Compared with reconstruction-only pretraining, the addition of anatomical--metabolic alignment reduced SSIM by 0.0026 and PSNR by 0.71~dB, and all pairwise comparisons of the synthesis metrics were significant after Holm adjustment (Supplementary Table~S4). In lesion localization and Ki-67 classification, \modelname{} achieved the highest AP$_{50}$ (0.721), AP$_{50:95}$ (0.302), AUROC (0.815), and AUPRC (0.915), and no significant differences among the three strategies were observed after Holm adjustment.

\subsection{Comparison with reference models}
\label{sec:results-reference}

In lesion segmentation, the mean Dice was 0.634 for \modelname{}, 0.632 for ImageNet frozen, and 0.575 for Scratch, and the difference between \modelname{} and Scratch was 0.059 (95\% CI, 0.031 to 0.089) (\cref{tab:objectives}). The mean FPV was 8.63, 8.51, and 5.41~mL and the mean FNV was 7.03, 3.68, and 14.43~mL for \modelname{}, ImageNet frozen, and Scratch, respectively. Dice increased with lesion volume, and \modelname{} and ImageNet frozen achieved similar Dice in each lesion-volume stratum (Supplementary Table~S7). Representative segmentations are shown in Supplementary Figure~S2.

In CT-to-PET synthesis, the SSIM was 0.945 for \modelname{}, 0.913 for ImageNet frozen, and 0.961 for Scratch, and the same order was observed for PSNR and MSE (\cref{tab:objectives}). The same order of SSIM was observed in the institutional and DX cohorts (Supplementary Table~S5 and Figure~S1). The localization AP of \modelname{} did not differ significantly from that of ImageNet frozen or Scratch (Supplementary Table~S8). In Ki-67 classification, the combination of \modelname{} features with radiomics yielded an AUROC of 0.815 and an AUPRC of 0.915, compared with 0.792 and 0.898 for radiomics alone ($p=0.328$ and $p=0.229$, respectively). The results of the whole-lung SUV statistics, MAE-Concat-PET/CT, and the sensitivity analyses are listed in Supplementary Tables~S9--S11.

\section{Discussion}
\label{sec:discussion}

This study tested the hypothesis that anatomical--metabolic alignment reduces false-positive predictions in reconstruction-based PET/CT pretraining without compromising lesion detection. The results were consistent with this hypothesis. The addition of alignment to denoising reconstruction reduced FPV by 44.6\% at a similar lesion detection rate. Alignment without reconstruction reduced the detection of small and low-uptake lesions. Anatomical context and local image information served complementary roles in PET/CT representation learning. These roles were not reflected in overall performance metrics and became apparent when the segmentation errors were examined by anatomical location and lesion characteristics.

The reduction in FPV was concentrated in bone and marrow and in the abdominal organs. These regions show physiological or benign FDG uptake that can resemble malignant activity~\citep{shreve1999pitfalls,cook2004pitfalls}. The interpretation of such uptake requires knowledge of the anatomical structure in which it occurs. In the second autoPET challenge, physiological uptake was a frequent source of false positives~\citep{dexl2026autopet2}. In LION, including organs with physiological uptake as auxiliary classes during training improved lesion segmentation from PET alone~\citep{pires2026lion}. The alignment objective matches each PET slice with its paired CT slice, and the encoder is thereby encouraged to represent the relationship between metabolic activity and anatomical location. Image reconstruction of each modality does not explicitly require this information. In the representative cases, uptake along the spine and sacrum of a lesion-negative patient and uptake in the normal liver parenchyma of a lesion-positive patient were predicted as lesions after reconstruction-only pretraining, and these false-positive predictions were largely absent with \modelname{}. The anatomical distribution of the reduction indicates that alignment helped to distinguish benign uptake from lesions through anatomical context and did not simply suppress predictions across the image. The threshold analysis supports this interpretation, because the FPV of \modelname{} remained lower than that of reconstruction-only pretraining at a matched lesion detection rate (\cref{fig:threshold-sensitivity}). This explicit objective distinguishes \modelname{} from existing PET/CT pretraining frameworks. FratMAE, MUST-PET, and LoRe-MIM relate the two modalities through masked reconstruction or image translation~\citep{oh2025fratmae,biswas2026mustpet,bhattacharya2026loremim}, and C2MAOT aligns the feature distributions of the two modalities by optimal transport~\citep{huang2025c2maot}. In \modelname{}, paired PET and CT slices are matched directly by contrastive learning. The controlled comparison isolated the contribution of this objective, because the three strategies differed only in their pretraining objectives.

Alignment alone did not preserve the information required for the detection of lesions with subtle local features. Alignment-only pretraining detected about half as many lesions smaller than 0.5~mL and lesions with SUV$_{\max}$ from 3 to less than 5 as \modelname{}, whereas all three strategies detected most large lesions and lesions of high uptake. Alignment-only pretraining also had a higher FNV than \modelname{} at a matched FPV, so the missed lesions were not explained by a more conservative operating point. The second autoPET challenge also found lower sensitivity for small or low-uptake lesions~\citep{dexl2026autopet2}. In 3D PET/CT lesion detection, the advantage of pretrained over random initialization was more pronounced for smaller lesions~\citep{liu2026multilesion}. Small lesions are difficult to detect because the partial-volume effect reduces their measured uptake~\citep{soret2007pve}. Their distinction from the surrounding tissue then depends on subtle local differences in intensity. The contrastive alignment objective operates on globally pooled representations of paired slices and does not require the preservation of these local differences. Denoising reconstruction requires the encoder to retain spatially resolved image information for the recovery of local intensities. The lower detection rate of small and low-uptake lesions with alignment-only pretraining shows that anatomical--metabolic alignment cannot substitute for local image representation. The two objectives make complementary contributions to lesion segmentation.

CT-to-PET synthesis provided a further assessment of the spatial information retained by the pretrained representations. The synthesis used frozen CT encoders and a readout with 3,909 trainable parameters, so its performance mainly reflected the information available in the pretrained features. Reconstruction-only pretraining achieved the highest synthesis fidelity, and the addition of alignment produced a small but significant reduction in SSIM and PSNR. This result agrees with the optimization targets of the two objectives. Reconstruction directly encourages the preservation of image intensities, whereas contrastive alignment emphasizes the features shared by the paired modalities. The synthesis and segmentation results together suggest that the main contribution of alignment is a representation of PET uptake in relation to its anatomical context and not an improvement in pixel-wise image recovery.

The effects of the pretraining objectives depended on the downstream task and on the level at which performance was evaluated. In lesion localization and Ki-67 classification, \modelname{} achieved the highest AP, AUROC, and AUPRC, and the differences among the three strategies were not significant. Ki-67 classification used global representations averaged over lung-containing slices without lesion delineation, whereas the segmentation analysis evaluated spatially localized predictions. FDG uptake is also only moderately associated with Ki-67 expression in lung cancer~\citep{shen2018fdgki67}, and proliferation status cannot be inferred from metabolic intensity alone. Overall metrics showed a similar insensitivity within the segmentation task. The Dice of the three strategies was similar despite their differences in FPV and in the detection of small lesions. Dice summarizes spatial overlap and does not indicate the anatomical origin of false-positive predictions or the characteristics of missed lesions. FPV, FNV, and lesion detection stratified by volume and SUV$_{\max}$ provide a more informative assessment of segmentation errors. This assessment is relevant to the automated estimation of tumor burden, because false-positive regions inflate the measured burden~\citep{gatidis2024autopet}. In autoPET3, patient- and lesion-level analyses identified systematic overestimation of tumor volume as a major source of error for tracer--center combinations not seen during training~\citep{dexl2027autopet3}.

Several limitations should be considered when interpreting these findings. Pretraining was performed on a single-center FDG PET/CT cohort acquired on one scanner model, so the learned representations reflect the acquisition and reconstruction characteristics of this system and the patient population of one institution. Each pretraining strategy was also trained once with a single set of loss weights. The reported confidence intervals therefore describe variability across patients, and the balance between reconstruction and alignment at other weightings remains unexplored. The comparison was restricted to configurations of one framework with a 2.5D encoder, and other PET/CT pretraining frameworks were not compared in the primary evaluation task. The relative performance of different approaches to cross-modal representation learning thus remains to be established. The analysis of segmentation errors was descriptive. The anatomical assignment of false-positive components relied on automated CT organ segmentation, and the proposed roles of the two objectives were inferred from the pattern of predictions rather than from direct examination of the learned features. The downstream evaluation was also limited in scope. Lesion segmentation was assessed on one public dataset with frozen encoders, and the effect of fine-tuning the encoder was not examined. The localization and Ki-67 cohorts were also small. Evaluation across institutions, scanner systems, tracers, and downstream tasks is needed to establish the generalizability of these findings.

\section{Conclusion}
\label{sec:conclusion}

This study introduced anatomical--metabolic alignment as a pretraining objective for self-supervised PET/CT representation learning. The alignment was learned from the paired images of hybrid PET/CT acquisition without clinical reports or manual annotations. Adding this objective to reconstruction-based pretraining reduced false-positive predictions mainly in bone marrow and abdominal organs and maintained lesion detection. This reduction persisted across probability thresholds. Reconstruction remained necessary for the detection of small lesions and lesions of low uptake. Alignment provided the anatomical context of metabolic activity, and reconstruction preserved local image detail. The combination of these complementary objectives is a practical strategy for the development of PET/CT foundation models.

\section*{CRediT authorship contribution statement}
\textbf{Rihui Zhang:} Conceptualization, Methodology, Software, Data curation, Investigation, Validation, Formal analysis, Visualization, Writing -- original draft.
\textbf{Haipeng Zhao:} Data curation, Resources, Investigation, Validation, Writing -- review \& editing.
\textbf{Chulong Zhang:} Investigation, Validation, Writing -- review \& editing.
\textbf{Xueling Zhang:} Investigation, Validation, Writing -- review \& editing.
\textbf{Pulin Sun:} Investigation, Validation, Writing -- review \& editing.
\textbf{Fang-Fang Yin:} Investigation, Validation, Writing -- review \& editing.
\textbf{Yuchun Zhu:} Conceptualization, Supervision, Funding acquisition, Project administration, Writing -- review \& editing.
\textbf{Yi Yang:} Conceptualization, Supervision, Funding acquisition, Project administration, Writing -- review \& editing.
\textbf{Zhenyu Yang:} Conceptualization, Supervision, Funding acquisition, Project administration, Writing -- review \& editing.

\section*{Declaration of competing interest}
The authors declare that they have no known competing financial interests or personal relationships that could have appeared to influence the work reported in this paper.

\section*{Ethics statement}
The retrospective study of the institutional FDG PET/CT cohort was approved by the Independent Medical Ethics Committee at the First People's Hospital of Kunshan (approval No.~2026-03-036-H00-K01). The requirement for informed consent was waived by the ethics committee.

\section*{Data and code availability}
The public FDG-PET-CT-Lesions and Lung-PET-CT-Dx collections are available from The Cancer Imaging Archive under their respective data-use terms. The institutional clinical PET/CT images cannot be released publicly due to patient privacy and institutional data-governance restrictions. Source code, pretrained model weights, derived patient-level splits, and model documentation will be made publicly available on GitHub upon acceptance of the manuscript.

\section*{Acknowledgments}
This work was supported by the National Natural Science Foundation of China (Grant No.~12405382) and the Department of Science and Technology of the Inner Mongolia Autonomous Region (Grant Nos.~2026YFSH0155 and 2026YFSH0156).

\bibliographystyle{plainnat}
\bibliography{references}

\end{document}


\begin{center}
{\Large\bfseries Supplementary Material\par}
\vspace{0.4em}
{\large Anatomical--Metabolic Alignment for Self-Supervised PET/CT Representation Learning\par}
\vspace{0.6em}
Rihui Zhang, Haipeng Zhao, Chulong Zhang, Xueling Zhang, Pulin Sun, Fang-Fang Yin, Yuchun Zhu, Yi Yang, and Zhenyu Yang
\end{center}

\vspace{1em}

\section{Institutional scanner and acquisition parameters}
\label{sec:scanner-acquisition}

All 3,314 institutional examinations were acquired on a United Imaging Healthcare uMI~780 PET/CT system with $^{18}$F-FDG using separate body and head protocols. PET images were reconstructed with a 3D iterative algorithm incorporating time-of-flight (TOF) and point-spread-function (PSF) modeling, and CT images were acquired at 120~kV. Acquisition metadata were available for all 3,314 analyzed patients. In 3,313 patients, the native slice thickness was 3.0~mm for CT and 2.68~mm for PET, and the CT slices were spaced at 1.5~mm. The remaining patient had a native slice thickness of 1.5~mm for both modalities. To characterize the acquisition parameters in more detail, archived raw DICOM headers were matched to the processed study volumes through \texttt{SeriesInstanceUID}. This matching yielded 764 body scans and 757 head scans (\cref{tab:scanner-acquisition}).

\begin{table}[H]
\centering
\caption{Acquisition and reconstruction parameters for the \texttt{SeriesInstanceUID}-matched raw DICOM subset of the institutional United Imaging Healthcare uMI~780 $^{18}$F-FDG PET/CT cohort. Continuous variables are reported as mean $\pm$ SD. Retrospective metadata did not uniformly record PET iteration/subset counts, post-filter settings, per-bed duration, or CT contrast status.}
\label{tab:scanner-acquisition}
\small
\setlength{\tabcolsep}{4pt}
\begin{tabularx}{\linewidth}{@{}>{\raggedright\arraybackslash}X *{2}{>{\centering\arraybackslash}p{0.28\linewidth}}@{}}
\toprule
Parameter & Body scans ($n=764$) & Head scans ($n=757$) \\
\midrule
Body weight (kg) & \meanstd{62.0}{10.6} & --- \\
Body mass index (kg/m$^2$) & \meanstd{23.1}{3.3} & --- \\
Injected $^{18}$F-FDG activity (MBq) & \meanstd{253.9}{50.0} & --- \\
PET uptake time (min) & \meanstd{50.3}{18.2} & \meanstd{57.9}{18.1} \\
CT tube voltage (kV) & 120 & 120 \\
CT tube current (mA) & \meanstd{226.7}{127.5} & 142 \\
CT slice thickness (3.0 / 1.5~mm, $n$) & 763 / 1 & 757 / 0 \\
PET slice thickness (2.68 / 1.5~mm, $n$) & 763 / 1 & 757 / 0 \\
CT slice spacing (mm) & 1.5 (763/764) & 1.5 (757/757) \\
CT reconstruction kernel & \shortstack{\texttt{B\_VSOFT\_A} (763),\\\texttt{B\_SOFT\_B} (1)} & \texttt{H\_VSOFT\_A} (757) \\
PET reconstruction & \multicolumn{2}{c}{3D iterative with TOF and PSF modeling} \\
\bottomrule
\end{tabularx}
\end{table}

\section{Pretraining convergence and computational cost}
\label{sec:pretraining-convergence}

All three pretraining strategies used the same initialization, pretraining split, input perturbations, and optimization settings, and each was evaluated with its epoch-10 encoder. \modelname{} pretraining was continued to 21 completed epochs to monitor convergence. On a single NVIDIA L20 GPU, training and validation took approximately 148~h through epoch 10 and 307~h through epoch 21, excluding the initial PCA fitting. The training and institutional validation losses plateaued by epoch 10, and the validation reconstruction and alignment losses showed no systematic further reduction through epoch 21.

\section{Ki-67 cohort and classifier settings}
\label{sec:classifier-settings}

The clinical and pathological characteristics of the 179-patient Ki-67 cohort are summarized in \cref{tab:ki67-baseline}. Whole-lung masks were aligned separately to the source CT and aligned PET volumes with nearest-neighbor interpolation. PyRadiomics~\citep{vangriethuysen2017pyradiomics} extracted 3D features from volumes resampled to isotropic 1-mm voxels (B-spline interpolation, fixed bin width of 25 in the native intensity scale, no additional normalization). The native scale was HU for CT and activity concentration in Bq/mL for the archived PET. After shape and diagnostic descriptors were excluded, 93 CT features (18 first-order and 75 texture features) and 18 PET first-order features remained.

Deep features were extracted from the full preprocessed 2.5D slices without lesion cropping. For each patient $p$, the slice-level global representations of each modality were averaged over the lung-containing slices $\mathcal{S}_p$:
\begin{equation}
\label{eq:patient-pooling}
\bar{r}_p^m=\frac{1}{|\mathcal{S}_p|}\sum_{k\in\mathcal{S}_p}r_{p,k}^m,
\qquad m\in\{\mathrm{CT},\mathrm{PET}\}.
\end{equation}
Each pretrained encoder provided the global representation defined in Section~2.3.1 of the main manuscript, and ImageNet frozen provided its GAP vector. Feature fusion combined the CT and PET deep features by their mean, their concatenation, or their difference.

Separate XGBoost classifiers~\citep{chen2016xgboost} were fitted to the deep features and the radiomic features, and their predicted probabilities were combined as
\begin{equation}
\label{eq:ki67-score-fusion}
p_{\mathrm{fused}}=(1-\alpha)p_{\mathrm{rad}}+\alpha p_{\mathrm{deep}},
\end{equation}
where $\alpha=0$ corresponds to radiomics alone.

Within each cross-validation fold, the radiomics branch applied training-fold median imputation without scaling or feature selection. The deep-feature branch applied median imputation either at native dimensionality or followed by standardization and either 20-feature ANOVA selection or full-SVD PCA without whitening. All preprocessing transformations and score-fusion parameters were fitted within each inner training fold and then refitted on the complete outer training fold. For the three pretraining strategies and ImageNet frozen, the mean, difference, and concatenation options of feature fusion were crossed with the three preprocessing options and the fusion weights $\alpha\in\{0.25, 0.5, 0.75, 1\}$, and radiomics alone ($\alpha=0$) was added as one further candidate, giving 37 candidates in total. For MAE-Concat-PET/CT, the three preprocessing options were applied to its native joint representation, giving 13 candidates. The deep-feature and radiomics XGBoost classifiers used the same hyperparameters (300 trees, maximum depth 3, learning rate 0.05, row and column subsampling 0.9, L2 regularization 1.0), and the positive-class weight was set to the training negative-to-positive ratio. Three whole-lung SUV statistics (i.e., the unclipped SUV$_{\max}$, SUV$_{\mathrm{mean}}$, and 95th-percentile SUV) were also evaluated directly as univariate scores within the whole-lung mask (\cref{tab:ki67}).

MAE-Concat-PET/CT~\citep{liu2026openptct} was evaluated for Ki-67 classification only because its pretraining data included autoPET examinations from the FDG-PET-CT-Lesions dataset. Because its design does not produce separate modality representations, it provided one 384-dimensional joint representation. For this model, paired source volumes were resampled to $2\times2\times3$~mm spacing and z-score normalized over the full body crop before being restricted to the lung-containing axial extent. Overlapping $96\times128\times128$ PET/CT windows (stride $48\times64\times64$) were encoded by the frozen SwinUNETRv2-Small encoder, and the 384-channel bottleneck features were aggregated with inverse-overlap coverage weighting after padded voxels were excluded.

\begin{table}[H]
\centering
\caption{Clinical and pathological characteristics of the 179-patient Ki-67 classification cohort. Values denote mean $\pm$ SD, $n$ (\%), or median [IQR]. Staging, smoking history, histologic grade, and treatment history were unavailable in structured retrospective records.}
\label{tab:ki67-baseline}
\small
\setlength{\tabcolsep}{4pt}
\begin{tabularx}{\linewidth}{@{}>{\raggedright\arraybackslash}X *{3}{>{\centering\arraybackslash}p{0.215\linewidth}}@{}}
\toprule
Characteristic & \shortstack{All\\($n=179$)} & \shortstack{Ki-67 $<10\%$\\($n=52$)} & \shortstack{Ki-67 $\geq10\%$\\($n=127$)} \\
\midrule
Age (years) & \meanstd{65.1}{10.0} & \meanstd{63.7}{10.3} & \meanstd{65.7}{9.9} \\
Male sex & 132 (73.7) & 29 (55.8) & 103 (81.1) \\
Female sex & 47 (26.3) & 23 (44.2) & 24 (18.9) \\
Adenocarcinoma & 102 (57.0) & 40 (76.9) & 62 (48.8) \\
Squamous cell carcinoma & 38 (21.2) & 1 (1.9) & 37 (29.1) \\
Small-cell carcinoma & 15 (8.4) & 0 (0.0) & 15 (11.8) \\
Other or unspecified subtype & 24 (13.4) & 11 (21.2) & 13 (10.2) \\
Ki-67 index (\%) & 30 [5--55] & 3 [2--5] & 40 [27.5--60] \\
PET/CT-to-pathology interval (days) & 5 [2--10.5] & 6 [2--29] & 4 [2--9] \\
Whole-lung SUV$_{\max}$ & 25.03 [15.70--42.74] & 18.25 [10.89--27.46] & 28.17 [19.37--45.23] \\
\bottomrule
\end{tabularx}
\end{table}

\section{Complete results of the pretraining strategies}
\label{sec:objective-supplement}

\Cref{tab:ablation} lists the mean $\pm$ SD of each metric for reconstruction-only pretraining, alignment-only pretraining, and \modelname{}. \Cref{tab:ablation-paired} lists all 30 paired comparisons between the three strategies, including the comparison between reconstruction-only and alignment-only pretraining that is not shown in the main manuscript. The comparisons used the test predictions of the selected downstream models.

\begin{table}[H]
\centering
\caption{Reconstruction-only pretraining, alignment-only pretraining, and \modelname{} evaluated with epoch-10 encoders. Values denote mean $\pm$ SD where applicable, and bold marks the best result per metric. Paired comparisons are listed in \cref{tab:ablation-paired} and shown in Fig.~2 of the main manuscript.}
\label{tab:ablation}
\small
\setlength{\tabcolsep}{6pt}
\begin{tabular}{@{}p{0.26\linewidth} *{3}{>{\centering\arraybackslash}p{0.21\linewidth}}@{}}
\toprule
\multicolumn{4}{@{}l}{\textit{Public FDG CT-to-PET synthesis ($n=180$ test patients)}} \\
Pretraining strategy & \shortstack{Full-image\\SSIM $\uparrow$} & PSNR (dB) $\uparrow$ & MSE ($\times10^{-4}$) $\downarrow$ \\
\midrule
Reconstruction-only & \textbf{\boldmath\meanstd{0.948}{0.014}} & \textbf{\boldmath\meanstd{33.80}{1.63}} & \textbf{\boldmath\meanstd{5.52}{1.79}} \\
Alignment-only & \meanstd{0.945}{0.014} & \meanstd{33.03}{1.61} & \meanstd{6.50}{2.04} \\
\modelname{} & \meanstd{0.945}{0.014} & \meanstd{33.09}{1.59} & \meanstd{6.40}{2.01} \\
\midrule
\multicolumn{4}{@{}l}{\textit{Paired Lung-PET-CT-Dx lesion localization ($n=20$ test patients)}} \\
Pretraining strategy & AP$_{50}$ $\uparrow$ & AP$_{50:95}$ $\uparrow$ & \\
\midrule
Reconstruction-only & 0.659 & 0.278 & \\
Alignment-only & 0.704 & 0.276 & \\
\modelname{} & \textbf{0.721} & \textbf{0.302} & \\
\midrule
\multicolumn{4}{@{}l}{\textit{Whole-volume FDG lesion segmentation (96 positive / 180 all test patients)}} \\
Pretraining strategy & Positive-case Dice $\uparrow$ & All-case FPV (mL) $\downarrow$ & Positive-case FNV (mL) $\downarrow$ \\
\midrule
Reconstruction-only & \meanstd{0.603}{0.244} & \meanstd{15.59}{35.73} & \meanstd{11.21}{45.29} \\
Alignment-only & \meanstd{0.610}{0.271} & \textbf{\boldmath\meanstd{6.54}{15.76}} & \meanstd{10.07}{21.79} \\
\modelname{} & \textbf{\boldmath\meanstd{0.634}{0.244}} & \meanstd{8.63}{21.36} & \textbf{\boldmath\meanstd{7.03}{17.74}} \\
\midrule
\multicolumn{4}{@{}l}{\textit{Patient-level Ki-67 classification ($n=179$, five-fold CV)}} \\
Pretraining strategy & AUROC $\uparrow$ & AUPRC $\uparrow$ & \\
\midrule
Reconstruction-only & \meanstd{0.805}{0.070} & \meanstd{0.902}{0.060} & \\
Alignment-only & \meanstd{0.773}{0.110} & \meanstd{0.882}{0.066} & \\
\modelname{} & \textbf{\boldmath\meanstd{0.815}{0.073}} & \textbf{\boldmath\meanstd{0.915}{0.045}} & \\
\bottomrule
\end{tabular}
\end{table}

\begin{table}[H]
\centering
\caption{Patient-level paired comparisons between pretraining strategies. Each difference is the first strategy minus the second strategy, and lower MSE, FPV, and FNV are better. The 95\% CIs are per-comparison percentile bootstrap intervals rather than simultaneous intervals. Raw two-sided $p$-values and Holm-adjusted $p$-values across all 30 comparisons are listed, and bold marks Holm-adjusted $p<0.05$.}
\label{tab:ablation-paired}
\scriptsize
\setlength{\tabcolsep}{3pt}
\begin{tabularx}{\linewidth}{@{}l >{\raggedright\arraybackslash}X r c c c@{}}
\toprule
Metric & Comparison & $n$ & Difference (95\% CI) & Raw $p$ & Holm $p$ \\
\midrule
\multicolumn{6}{@{}l}{\textit{Public FDG CT-to-PET synthesis}} \\
SSIM & \modelname{} $-$ Reconstruction-only & 180 & $-$0.00256 ($-$0.00268 to $-$0.00244) & $<0.001$ & \textbf{\boldmath$<0.001$} \\
SSIM & \modelname{} $-$ Alignment-only & 180 & $+$0.00054 ($+$0.00044 to $+$0.00064) & $<0.001$ & \textbf{\boldmath$<0.001$} \\
SSIM & Reconstruction-only $-$ Alignment-only & 180 & $+$0.00310 ($+$0.00300 to $+$0.00320) & $<0.001$ & \textbf{\boldmath$<0.001$} \\
PSNR (dB) & \modelname{} $-$ Reconstruction-only & 180 & $-$0.7136 ($-$0.7583 to $-$0.6698) & $<0.001$ & \textbf{\boldmath$<0.001$} \\
PSNR (dB) & \modelname{} $-$ Alignment-only & 180 & $+$0.0553 ($+$0.0260 to $+$0.0842) & $<0.001$ & \textbf{0.005} \\
PSNR (dB) & Reconstruction-only $-$ Alignment-only & 180 & $+$0.7690 ($+$0.7345 to $+$0.8031) & $<0.001$ & \textbf{\boldmath$<0.001$} \\
MSE ($\times10^{-4}$) & \modelname{} $-$ Reconstruction-only & 180 & $+$0.88219 ($+$0.81805 to $+$0.95034) & $<0.001$ & \textbf{\boldmath$<0.001$} \\
MSE ($\times10^{-4}$) & \modelname{} $-$ Alignment-only & 180 & $-$0.10346 ($-$0.14087 to $-$0.06670) & $<0.001$ & \textbf{\boldmath$<0.001$} \\
MSE ($\times10^{-4}$) & Reconstruction-only $-$ Alignment-only & 180 & $-$0.98566 ($-$1.05178 to $-$0.92137) & $<0.001$ & \textbf{\boldmath$<0.001$} \\
\midrule
\multicolumn{6}{@{}l}{\textit{DX lesion localization}} \\
AP$_{50}$ & \modelname{} $-$ Reconstruction-only & 20 & $+$0.0620 ($-$0.0013 to $+$0.1443) & 0.091 & 1.000 \\
AP$_{50}$ & \modelname{} $-$ Alignment-only & 20 & $+$0.0167 ($-$0.0397 to $+$0.0650) & 0.522 & 1.000 \\
AP$_{50}$ & Reconstruction-only $-$ Alignment-only & 20 & $-$0.0453 ($-$0.1404 to $+$0.0374) & 0.316 & 1.000 \\
AP$_{50:95}$ & \modelname{} $-$ Reconstruction-only & 20 & $+$0.0247 ($-$0.0124 to $+$0.0633) & 0.196 & 1.000 \\
AP$_{50:95}$ & \modelname{} $-$ Alignment-only & 20 & $+$0.0265 ($-$0.0077 to $+$0.0515) & 0.085 & 1.000 \\
AP$_{50:95}$ & Reconstruction-only $-$ Alignment-only & 20 & $+$0.0019 ($-$0.0547 to $+$0.0479) & 0.947 & 1.000 \\
\midrule
\multicolumn{6}{@{}l}{\textit{FDG lesion segmentation}} \\
Dice & \modelname{} $-$ Reconstruction-only & 96 & $+$0.0312 ($+$0.0036 to $+$0.0588) & 0.030 & 0.532 \\
Dice & \modelname{} $-$ Alignment-only & 96 & $+$0.0236 ($-$0.0038 to $+$0.0518) & 0.099 & 1.000 \\
Dice & Reconstruction-only $-$ Alignment-only & 96 & $-$0.0076 ($-$0.0410 to $+$0.0280) & 0.670 & 1.000 \\
FPV (mL) & \modelname{} $-$ Reconstruction-only & 180 & $-$6.9532 ($-$10.4099 to $-$3.6721) & $<0.001$ & \textbf{\boldmath$<0.001$} \\
FPV (mL) & \modelname{} $-$ Alignment-only & 180 & $+$2.0895 ($-$0.2899 to $+$4.6627) & 0.101 & 1.000 \\
FPV (mL) & Reconstruction-only $-$ Alignment-only & 180 & $+$9.0427 ($+$5.0262 to $+$13.5043) & $<0.001$ & \textbf{\boldmath$<0.001$} \\
FNV (mL) & \modelname{} $-$ Reconstruction-only & 96 & $-$4.1724 ($-$12.6257 to $+$0.4801) & 0.294 & 1.000 \\
FNV (mL) & \modelname{} $-$ Alignment-only & 96 & $-$3.0369 ($-$5.3862 to $-$1.1015) & 0.002 & \textbf{0.031} \\
FNV (mL) & Reconstruction-only $-$ Alignment-only & 96 & $+$1.1355 ($-$4.6004 to $+$10.4550) & 0.998 & 1.000 \\
\midrule
\multicolumn{6}{@{}l}{\textit{Ki-67 classification}} \\
AUROC & \modelname{} $-$ Reconstruction-only & 179 & $+$0.0103 ($-$0.0429 to $+$0.0608) & 0.695 & 1.000 \\
AUROC & \modelname{} $-$ Alignment-only & 179 & $+$0.0425 ($-$0.0026 to $+$0.0900) & 0.071 & 1.000 \\
AUROC & Reconstruction-only $-$ Alignment-only & 179 & $+$0.0322 ($-$0.0217 to $+$0.0883) & 0.249 & 1.000 \\
AUPRC & \modelname{} $-$ Reconstruction-only & 179 & $+$0.0132 ($-$0.0238 to $+$0.0427) & 0.455 & 1.000 \\
AUPRC & \modelname{} $-$ Alignment-only & 179 & $+$0.0329 ($+$0.0008 to $+$0.0616) & 0.036 & 0.608 \\
AUPRC & Reconstruction-only $-$ Alignment-only & 179 & $+$0.0197 ($-$0.0103 to $+$0.0545) & 0.235 & 1.000 \\
\bottomrule
\end{tabularx}
\end{table}

\section{Complete results of \modelname{} and the reference models}
\label{sec:full-results}

\begin{figure}[H]
\centering
\includegraphics[width=\linewidth,height=0.71\textheight,keepaspectratio]{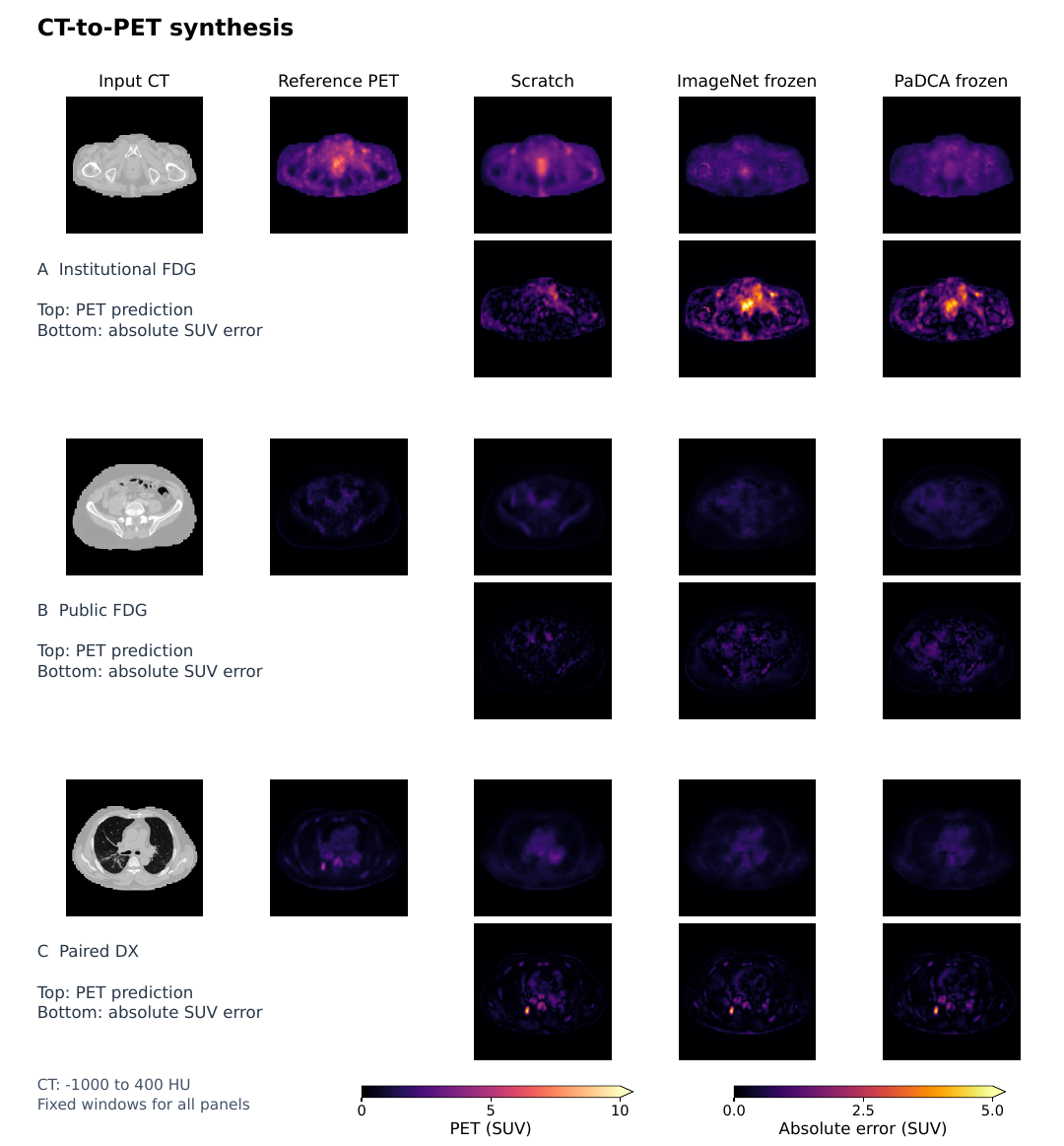}
\caption{Representative CT-to-PET synthesis predictions (top) and absolute SUV error maps (bottom) across the three test cohorts. Display windows: $-1000$ to $400$~HU (CT), 0--10 SUV (PET), and 0--5 SUV (error).}
\label{fig:synthesis-representative}
\end{figure}

\begin{figure}[H]
\centering
\includegraphics[width=\linewidth,height=0.77\textheight,keepaspectratio]{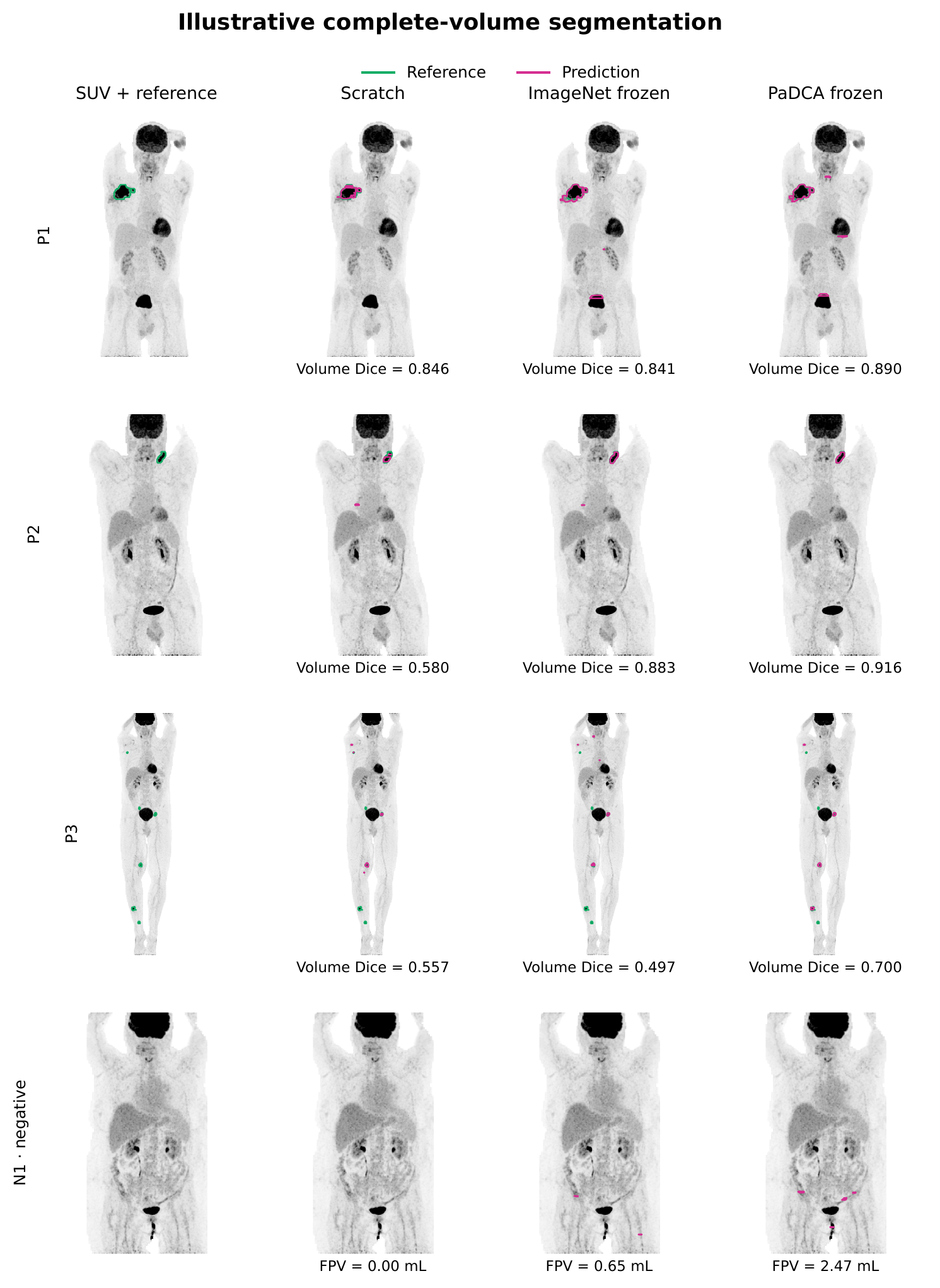}
\caption{Coronal MIPs of whole-volume FDG segmentation for three positive cases (P1--P3) and one median-FPV negative case (N1), showing reference (green) and predicted (magenta) contours with 3D whole-volume Dice or FPV (SUV window 0--10).}
\label{fig:fdg-representative-mip}
\end{figure}

\begin{figure}[H]
  \centering
  \includegraphics[width=\linewidth,height=0.68\textheight,keepaspectratio]{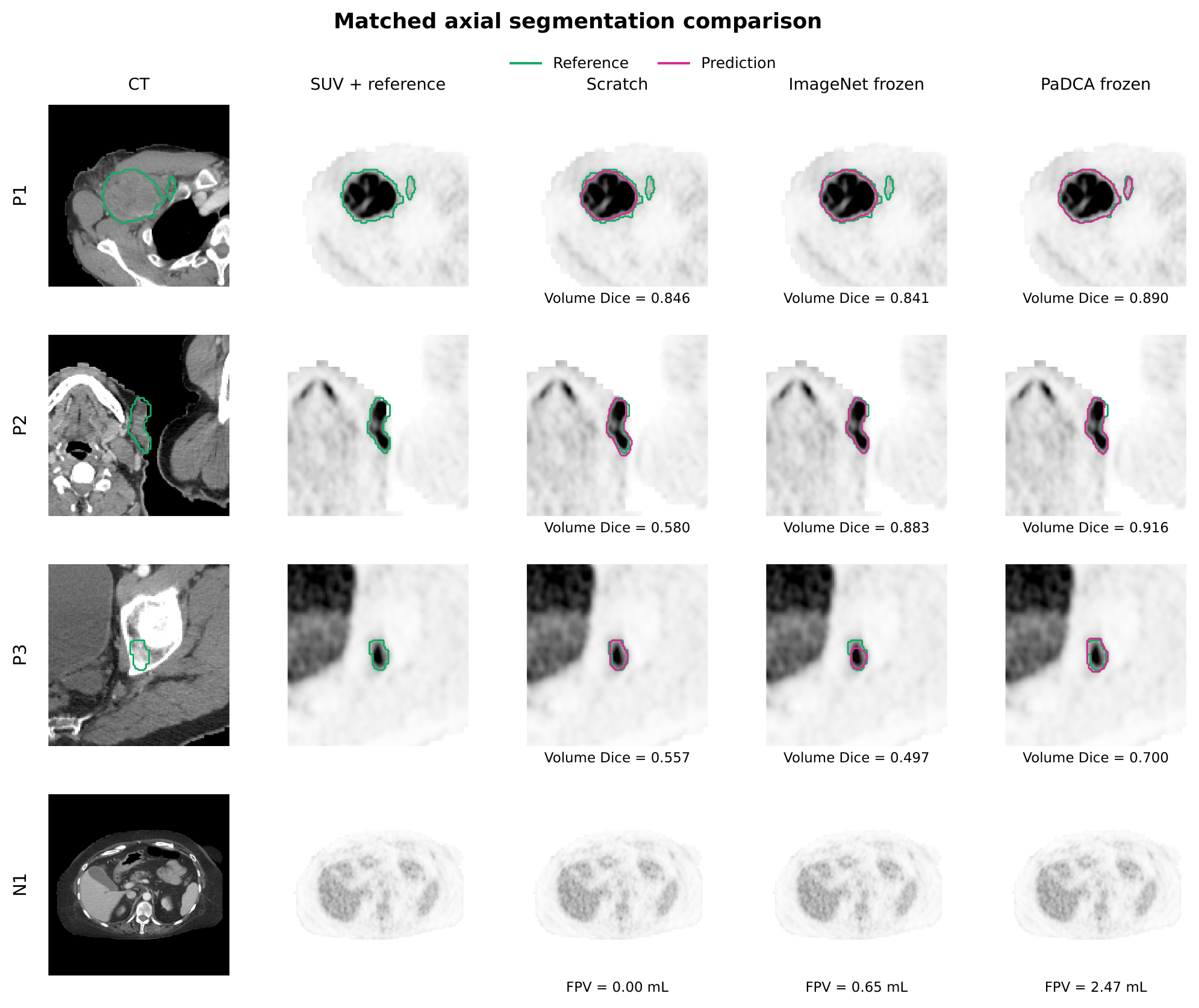}
  \caption{Matched axial views for the four FDG-PET-CT-Lesions test cases shown as coronal MIPs in \cref{fig:fdg-representative-mip} (largest lesion slice for P1--P3; mid-volume slice for N1; CT window $-160$ to $240$~HU, SUV 0--10). Scores indicate 3D whole-volume metrics.}
  \label{fig:fdg-representative-axial}
\end{figure}

\begin{figure}[H]
\centering
\includegraphics[width=0.84\linewidth]{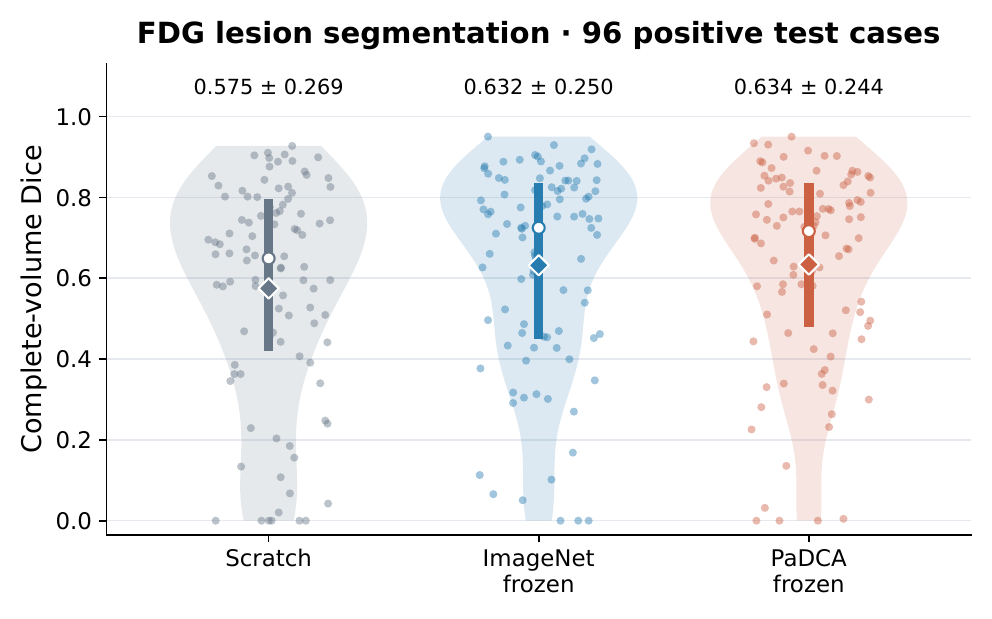}
\caption{Whole-volume Dice for 96 lesion-positive test cases. Open circles mark medians, diamonds mark means, and labels show mean~$\pm$~SD.}
\label{fig:fdg-dice-paired}
\end{figure}

\begin{figure}[H]
\centering
\includegraphics[width=\linewidth]{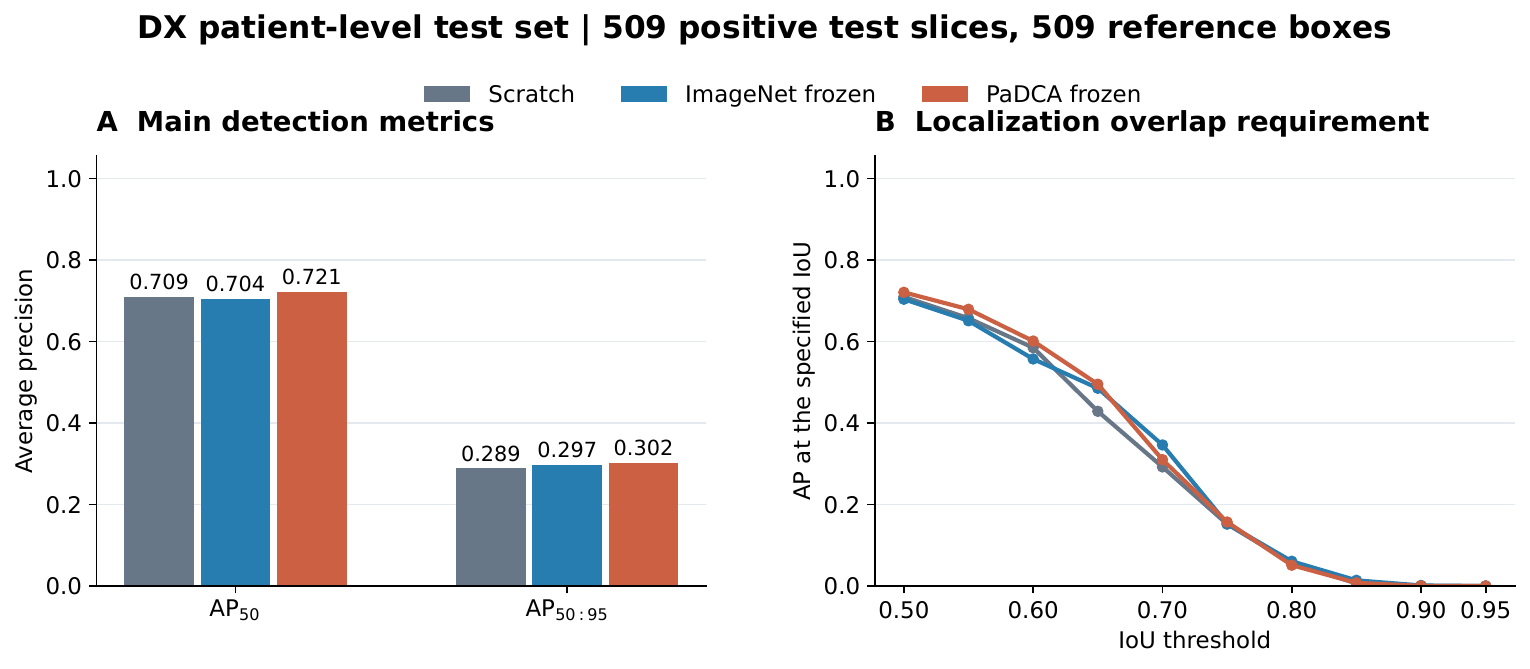}
\caption{Lesion localization on the Lung-PET-CT-Dx patient-level test set ($n=20$ test patients): (A) COCO AP$_{50}$ and AP$_{50:95}$, and (B) AP across individual IoU thresholds (up to 100 detections per slice).}
\label{fig:dx-performance}
\end{figure}

\begin{figure}[H]
\centering
\includegraphics[width=\linewidth,height=0.70\textheight,keepaspectratio]{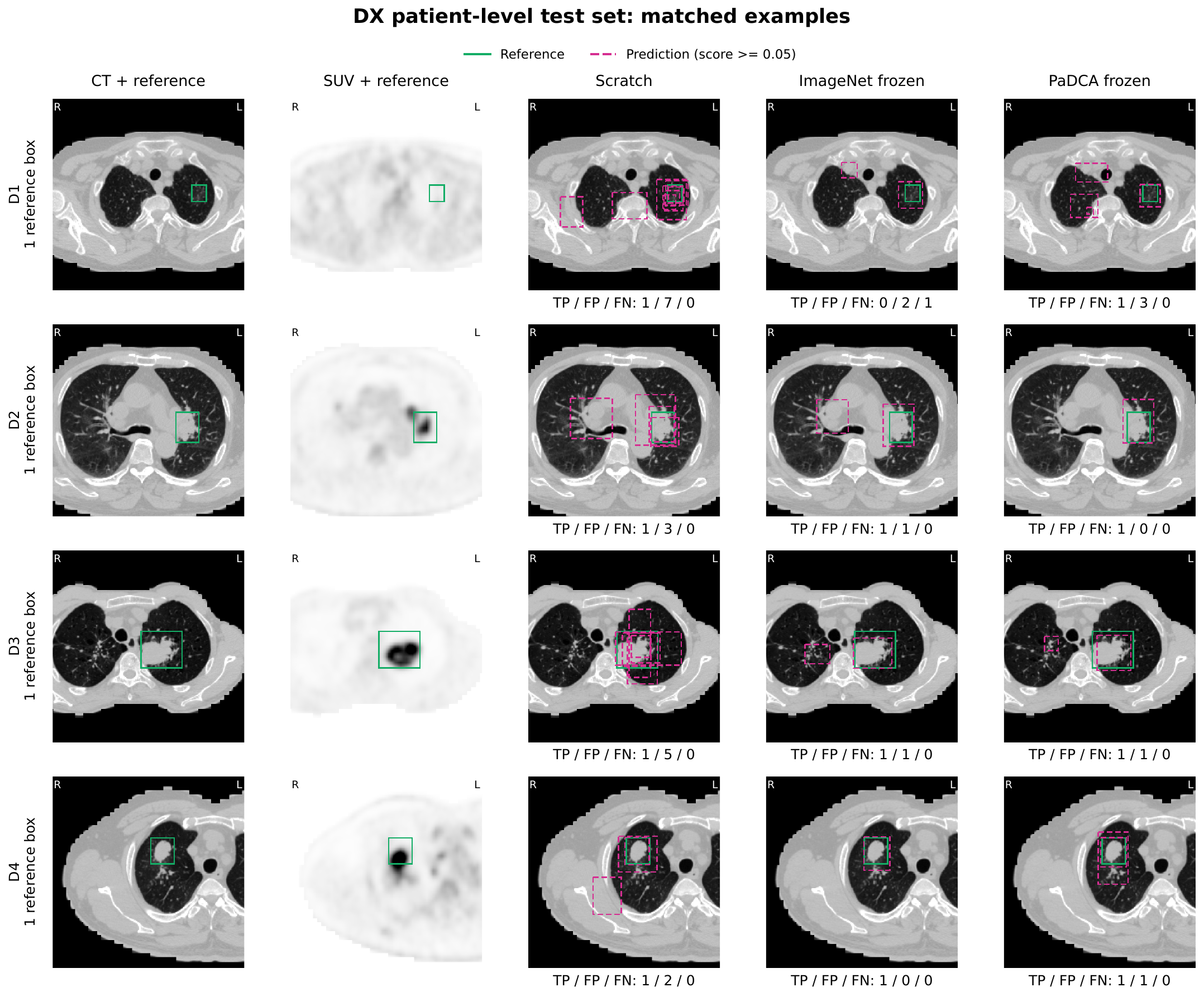}
\caption{Qualitative localization on the Lung-PET-CT-Dx patient-level test set. Four test patients and one positive slice per patient were sampled without using model predictions. Green boxes show references; dashed magenta boxes show detections scoring at least 0.05. True positives, false positives, and false negatives were defined at IoU 0.5. Display windows: $-1000$ to $400$~HU (CT) and 0--10 (SUV).}
\label{fig:dx-representative}
\end{figure}

\begin{figure}[H]
\centering
\includegraphics[width=\linewidth]{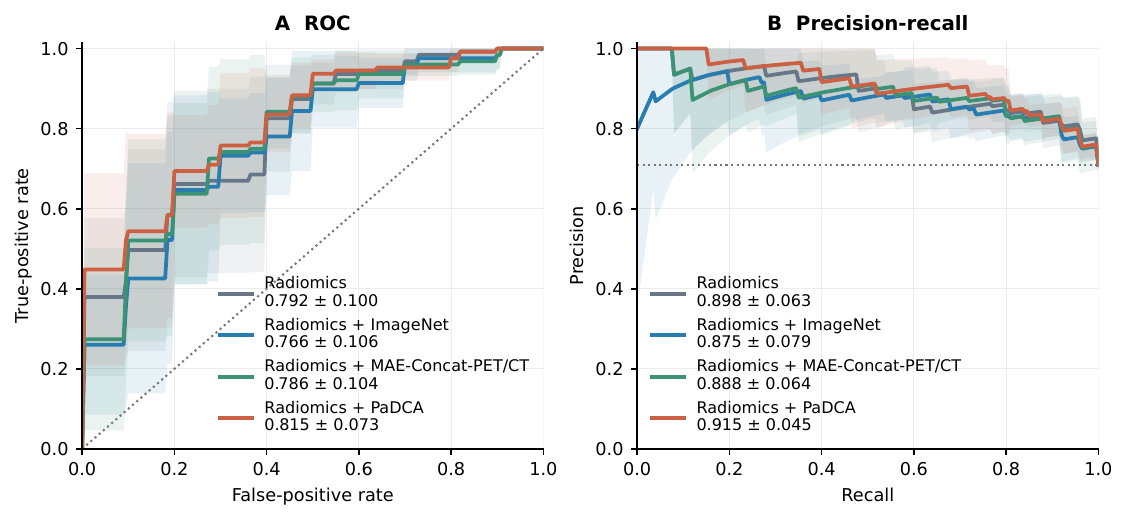}
\caption{Five-fold macro-averaged (A) ROC and (B) precision--recall curves for Ki-67 classification (mean $\pm$ SD). Dotted lines denote chance level and positive-class prevalence.}
\label{fig:ki67-roc-pr}
\end{figure}

This section lists the complete metrics of \modelname{} and the reference models, summarized in Table~2 of the main manuscript. \Cref{tab:synthesis} lists all CT-to-PET synthesis metrics, including the institutional and DX test cohorts, and \cref{fig:synthesis-representative} shows representative synthesis predictions. \Cref{tab:segmentation,tab:fdg-volume-stratified} and \cref{fig:fdg-representative-mip,fig:fdg-representative-axial,fig:fdg-dice-paired} describe FDG lesion segmentation. \Cref{tab:dx-empty-slices} and \cref{fig:dx-performance,fig:dx-representative} describe DX lesion localization, including the full-slice evaluation on all 3,315 aligned slices of the 20 test patients. \Cref{tab:ki67,tab:ki67-alpha-sensitivity,tab:ki67-adenocarcinoma} and \cref{fig:ki67-roc-pr} describe Ki-67 classification. The selected fusion weights and the concatenation sensitivity analysis are listed in \cref{tab:ki67-alpha-sensitivity}. The concatenation sensitivity analysis restricted the feature fusion of \modelname{} and ImageNet frozen to CT/PET concatenation, so that the search space matched that of MAE-Concat-PET/CT. The two adenocarcinoma analyses are listed in \cref{tab:ki67-adenocarcinoma}. The first evaluated the primary models in the adenocarcinoma patients of each outer test fold. The second refitted the classifiers and inner cross-validation using only the adenocarcinoma training patients, with the encoders kept frozen.

\begin{table}[H]
\centering
\caption{Frozen CT-to-PET synthesis across three test cohorts (patient-level mean $\pm$ SD in the transformed PET space). Bold marks the best mean per cohort and metric.}
\label{tab:synthesis}
\small
\setlength{\tabcolsep}{6pt}
\begin{tabular}{@{}l c c c@{}}
\toprule
Model & Full-image SSIM $\uparrow$ & PSNR (dB) $\uparrow$ & MSE ($\times10^{-4}$) $\downarrow$ \\
\midrule
\multicolumn{4}{@{}l}{\textit{Institutional FDG: 663 test patients}} \\
Scratch & \textbf{\boldmath\meanstd{0.957}{0.016}} & \textbf{\boldmath\meanstd{29.42}{3.74}} & \textbf{\boldmath\meanstd{22.22}{33.48}} \\
ImageNet frozen & \meanstd{0.869}{0.016} & \meanstd{28.18}{3.13} & \meanstd{23.82}{33.69} \\
\modelname{} frozen & \meanstd{0.939}{0.013} & \meanstd{27.85}{2.73} & \meanstd{23.58}{29.52} \\
\addlinespace
\multicolumn{4}{@{}l}{\textit{Public FDG: 180 test patients}} \\
Scratch & \textbf{\boldmath\meanstd{0.961}{0.013}} & \textbf{\boldmath\meanstd{36.02}{2.08}} & \textbf{\boldmath\meanstd{3.51}{1.51}} \\
ImageNet frozen & \meanstd{0.913}{0.016} & \meanstd{32.79}{1.53} & \meanstd{6.65}{2.02} \\
\modelname{} frozen & \meanstd{0.945}{0.014} & \meanstd{33.09}{1.59} & \meanstd{6.40}{2.01} \\
\addlinespace
\multicolumn{4}{@{}l}{\textit{Natively paired DX: 20 test patients}} \\
Scratch & \textbf{\boldmath\meanstd{0.966}{0.009}} & \textbf{\boldmath\meanstd{35.73}{1.56}} & \textbf{\boldmath\meanstd{3.35}{1.40}} \\
ImageNet frozen & \meanstd{0.934}{0.010} & \meanstd{34.76}{1.36} & \meanstd{3.96}{1.45} \\
\modelname{} frozen & \meanstd{0.958}{0.010} & \meanstd{34.75}{1.51} & \meanstd{4.07}{1.66} \\
\bottomrule
\end{tabular}
\end{table}

\begin{table}[H]
\centering
\caption{Whole-volume FDG lesion segmentation on FDG-PET-CT-Lesions (patient-level mean $\pm$ SD; Dice and FNV over 96 positive cases, FPV over all 180 cases). Bold marks the best mean per column.}
\label{tab:segmentation}
\small
\begin{tabular}{@{}l c c c@{}}
\toprule
Model & Dice $\uparrow$ & FPV (mL) $\downarrow$ & FNV (mL) $\downarrow$ \\
\midrule
Scratch & \meanstd{0.575}{0.269} & \textbf{\boldmath\meanstd{5.41}{14.17}} & \meanstd{14.43}{49.60} \\
ImageNet frozen & \meanstd{0.632}{0.250} & \meanstd{8.51}{19.58} & \textbf{\boldmath\meanstd{3.68}{6.17}} \\
\modelname{} frozen & \textbf{\boldmath\meanstd{0.634}{0.244}} & \meanstd{8.63}{21.36} & \meanstd{7.03}{17.74} \\
\bottomrule
\end{tabular}
\end{table}

\begin{table}[H]
\centering
\caption{Whole-volume FDG lesion segmentation Dice (patient-level mean $\pm$ SD) stratified by total reference lesion volume across all 96 lesion-positive test patients. Bold marks the best mean per stratum.}
\label{tab:fdg-volume-stratified}
\small
\setlength{\tabcolsep}{4pt}
\begin{tabularx}{\linewidth}{@{}>{\raggedright\arraybackslash}X r c c c@{}}
\toprule
Total reference lesion volume & $n$ & Scratch & \shortstack{ImageNet\\frozen} & \shortstack{\modelname{}\\frozen} \\
\midrule
$<1$~mL & 2 & \meanstd{0.000}{0.000} & \meanstd{0.000}{0.000} & \textbf{\boldmath\meanstd{0.002}{0.003}} \\
$1$--$<10$~mL & 15 & \meanstd{0.312}{0.256} & \meanstd{0.332}{0.227} & \textbf{\boldmath\meanstd{0.351}{0.220}} \\
$\ge10$~mL & 79 & \meanstd{0.639}{0.225} & \textbf{\boldmath\meanstd{0.705}{0.184}} & \meanstd{0.704}{0.182} \\
\midrule
All positive test cases & 96 & \meanstd{0.575}{0.269} & \meanstd{0.632}{0.250} & \textbf{\boldmath\meanstd{0.634}{0.244}} \\
\bottomrule
\end{tabularx}
\end{table}

\begin{table}[H]
\centering
\caption{Paired PET/CT localization on Lung-PET-CT-Dx across lesion-positive slices (509 slices) and all aligned test slices (3,315 slices from 20 test patients, including 2,806 reference-empty slices). The rightmost column reports the prediction burden on reference-empty slices at a confidence threshold of 0.05. Bold marks the best value per column.}
\label{tab:dx-empty-slices}
\small
\setlength{\tabcolsep}{4pt}
\begin{tabularx}{\linewidth}{@{}l *{3}{>{\centering\arraybackslash}X}@{}}
\toprule
Model & \shortstack{Positive-only\\AP$_{50}$ / AP$_{50:95}$ $\uparrow$} & \shortstack{All-slice\\AP$_{50}$ / AP$_{50:95}$ $\uparrow$} & \shortstack{Boxes / empty slice\\($\ge0.05$) $\downarrow$} \\
\midrule
Scratch & 0.709 / 0.289 & \textbf{0.612} / 0.252 & 3.399 \\
ImageNet frozen & 0.704 / 0.297 & 0.564 / 0.252 & 1.184 \\
\modelname{} frozen & \textbf{0.721} / \textbf{0.302} & 0.587 / \textbf{0.254} & \textbf{0.993} \\
\bottomrule
\end{tabularx}
\end{table}

\begin{table}[H]
\centering
\caption{Patient-level Ki-67 ($\geq10\%$) classification ($n=179$; five-fold mean $\pm$ SD) comparing whole-lung semi-quantitative PET and radiomics baselines against score-level fusion with frozen deep representations. Bold marks the best mean.}
\label{tab:ki67}
\small
\setlength{\tabcolsep}{8pt}
\begin{tabular}{@{}l c c@{}}
\toprule
Model & AUROC $\uparrow$ & AUPRC $\uparrow$ \\
\midrule
Whole-lung SUV$_{\max}$ & \meanstd{0.695}{0.068} & \meanstd{0.827}{0.075} \\
Whole-lung SUV$_{\mathrm{mean}}$ & \meanstd{0.503}{0.073} & \meanstd{0.747}{0.069} \\
Whole-lung 95th-percentile SUV & \meanstd{0.540}{0.071} & \meanstd{0.768}{0.069} \\
Radiomics & \meanstd{0.792}{0.100} & \meanstd{0.898}{0.063} \\
Radiomics + ImageNet & \meanstd{0.766}{0.106} & \meanstd{0.875}{0.079} \\
Radiomics + MAE-Concat-PET/CT & \meanstd{0.786}{0.104} & \meanstd{0.888}{0.064} \\
Radiomics + \modelname{} & \textbf{\boldmath\meanstd{0.815}{0.073}} & \textbf{\boldmath\meanstd{0.915}{0.045}} \\
\bottomrule
\end{tabular}
\end{table}

\begin{table}[H]
\centering
\caption{Per-fold deep fusion weights ($\alpha$) selected under the primary nested protocol and comparison against a matched 13-candidate sensitivity protocol restricting the feature fusion of \modelname{} and ImageNet to CT/PET concatenation (five-fold mean $\pm$ SD). Bold marks the best mean.}
\label{tab:ki67-alpha-sensitivity}
\small
\setlength{\tabcolsep}{3pt}
\begin{tabularx}{\linewidth}{@{}>{\raggedright\arraybackslash}X ccccc c c@{}}
\toprule
Model & F1 & F2 & F3 & F4 & F5 & \shortstack{Matched\\AUROC} & \shortstack{Matched\\AUPRC} \\
\midrule
Radiomics & --- & --- & --- & --- & --- & \textbf{\boldmath\meanstd{0.792}{0.100}} & \meanstd{0.898}{0.063} \\
Radiomics + ImageNet & 0.25 & 0.50 & 0.50 & 0.25 & 0.50 & \textbf{\boldmath\meanstd{0.792}{0.085}} & \meanstd{0.891}{0.062} \\
Radiomics + MAE-Concat-PET/CT & 0.25 & 0.50 & 0.00 & 0.25 & 0.50 & \meanstd{0.786}{0.104} & \meanstd{0.888}{0.064} \\
Radiomics + \modelname{} & 0.25 & 0.25 & 0.25 & 0.50 & 0.50 & \meanstd{0.790}{0.066} & \textbf{\boldmath\meanstd{0.901}{0.046}} \\
\bottomrule
\end{tabularx}
\end{table}

\begin{table}[H]
\centering
\caption{Ki-67 ($\geq10\%$) classification sensitivity analysis restricted to pathology-confirmed lung adenocarcinoma ($n=102$: 62 high, 40 low) using the same outer five-fold patient partitions (five-fold mean $\pm$ SD, AUROC / AUPRC). The left columns evaluate the primary models in adenocarcinoma patients, and the right columns refit the classifiers and inner cross-validation using only adenocarcinoma training patients with frozen encoders. Bold marks the best mean per column.}
\label{tab:ki67-adenocarcinoma}
\small
\setlength{\tabcolsep}{3pt}
\begin{tabularx}{\linewidth}{@{}>{\raggedright\arraybackslash}X c c c c@{}}
\toprule
 & \multicolumn{2}{c}{\shortstack{Primary model\\evaluated on ADC}} & \multicolumn{2}{c}{\shortstack{Refitted strictly\\on ADC}} \\
\cmidrule(lr){2-3} \cmidrule(lr){4-5}
Model & AUROC $\uparrow$ & AUPRC $\uparrow$ & AUROC $\uparrow$ & AUPRC $\uparrow$ \\
\midrule
Radiomics & \meanstd{0.770}{0.087} & \meanstd{0.836}{0.086} & \meanstd{0.725}{0.051} & \meanstd{0.822}{0.057} \\
Radiomics + ImageNet & \meanstd{0.727}{0.082} & \meanstd{0.795}{0.081} & \meanstd{0.663}{0.105} & \meanstd{0.780}{0.042} \\
Radiomics + MAE-Concat-PET/CT & \meanstd{0.758}{0.121} & \meanstd{0.818}{0.132} & \meanstd{0.690}{0.112} & \meanstd{0.802}{0.071} \\
Radiomics + \modelname{} & \textbf{\boldmath\meanstd{0.786}{0.049}} & \textbf{\boldmath\meanstd{0.857}{0.067}} & \textbf{\boldmath\meanstd{0.750}{0.101}} & \textbf{\boldmath\meanstd{0.833}{0.075}} \\
\bottomrule
\end{tabularx}
\end{table}

\section{Analysis of segmentation errors}
\label{sec:error-analysis}

\begin{figure}[H]
\centering
\includegraphics[width=\linewidth]{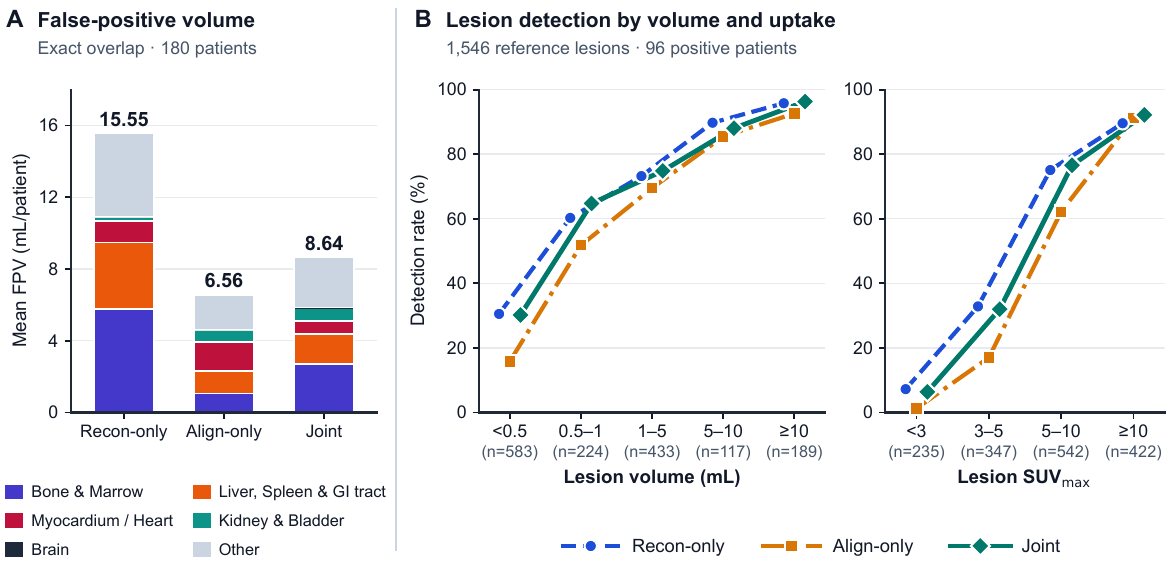}
\caption{Error analysis with false-positive components assigned by exact overlap only. (A) Mean FPV per patient ($n=180$) in each anatomical group. (B) Lesion detection rates stratified by lesion volume and SUV$_{\max}$, identical to Figure~3B of the main manuscript. Joint denotes \modelname{}.}
\label{fig:error-mechanism-exact}
\end{figure}

This section lists the anatomical grouping and the complete results of the error analysis summarized in Figures~3 to~5 of the main manuscript. The analysis used predictions regenerated with deterministic inference, and the resulting patient-level FPV and FNV differed from the values in Table~2 of the main manuscript by no more than 0.04~mL. \Cref{tab:organ-groups} lists the TotalSegmentator~\citep{wasserthal2023totalsegmentator} labels assigned to each anatomical group. \Cref{tab:fpv-organ} lists the mean FPV of each group with and without the 2-voxel neighborhood, and \cref{fig:error-mechanism-exact} shows the distribution obtained without the neighborhood. \Cref{tab:lesion-detection} lists the lesion detection rates in each stratum of lesion volume and SUV$_{\max}$.

\begin{table}[H]
\centering
\caption{TotalSegmentator labels (version 2.13.0, total task) assigned to the six anatomical groups used in the false-positive analysis. Each false-positive component was assigned to the group whose labels covered most of its voxels. Components without any overlapping label were assigned within a 2-voxel neighborhood, and components without a neighboring label were assigned to other tissues. Ties were resolved in the order of the groups listed in the table.}
\label{tab:organ-groups}
\small
\begin{tabularx}{\linewidth}{@{}>{\raggedright\arraybackslash}p{0.22\linewidth} >{\raggedright\arraybackslash}X@{}}
\toprule
Anatomical group & TotalSegmentator labels \\
\midrule
Brain & Brain \\
Myocardium & Heart and left atrial appendage \\
Kidney and bladder & Left and right kidneys, left and right kidney cysts, and urinary bladder \\
Abdominal organs & Liver, spleen, stomach, duodenum, small bowel, colon, and esophagus \\
Bone and marrow & Skull, cervical vertebrae (C1 to C7), thoracic vertebrae (T1 to T12), lumbar vertebrae (L1 to L5), S1 vertebra, sacrum, left and right ribs 1 to 12, sternum, and left and right clavicles, scapulae, humeri, hips, and femurs \\
Other tissues & Lung lobes, trachea, thyroid gland, spinal cord, adrenal glands, pancreas, gallbladder, prostate, costal cartilages, major vessels (i.e., aorta, brachiocephalic trunk and veins, common carotid and subclavian arteries, iliac arteries and veins, superior and inferior venae cavae, portal and splenic veins, and pulmonary veins), and autochthonous, gluteal, and iliopsoas muscles, together with components without any organ label \\
\bottomrule
\end{tabularx}
\end{table}

\begin{table}[H]
\centering
\caption{Mean FPV per patient (mL) assigned to each anatomical group for the three pretraining strategies ($n=180$ test patients). Values in parentheses are the numbers of patients with false positives in the group. The upper block assigns components by exact overlap with organ labels, and the lower block additionally uses a 2-voxel neighborhood for components without direct overlap (main analysis in Figure~3A of the main manuscript). The number and the mean volume of all false-positive components are listed in the last two rows. Values were obtained from the deterministic inference described above.}
\label{tab:fpv-organ}
\small
\setlength{\tabcolsep}{6pt}
\begin{tabular}{@{}l c c c@{}}
\toprule
Anatomical group & Reconstruction-only & Alignment-only & \modelname{} \\
\midrule
\multicolumn{4}{@{}l}{\textit{Exact overlap}} \\
Brain & 0.00 (0) & 0.00 (0) & 0.03 (2) \\
Myocardium & 1.20 (34) & 1.61 (26) & 0.72 (15) \\
Kidney and bladder & 0.21 (6) & 0.66 (12) & 0.72 (12) \\
Abdominal organs & 3.70 (64) & 1.27 (39) & 1.67 (48) \\
Bone and marrow & 5.78 (54) & 1.05 (20) & 2.71 (46) \\
Other tissues & 4.66 (120) & 1.97 (73) & 2.80 (107) \\
Total & 15.55 & 6.56 & 8.64 \\
\addlinespace
\multicolumn{4}{@{}l}{\textit{With 2-voxel neighborhood}} \\
Brain & 0.00 (0) & 0.00 (0) & 0.03 (2) \\
Myocardium & 1.20 (35) & 1.61 (27) & 0.72 (16) \\
Kidney and bladder & 0.21 (7) & 0.66 (12) & 0.72 (12) \\
Abdominal organs & 3.72 (65) & 1.27 (39) & 1.67 (49) \\
Bone and marrow & 6.12 (60) & 1.25 (25) & 2.83 (55) \\
Other tissues & 4.30 (117) & 1.77 (72) & 2.68 (100) \\
Total & 15.55 & 6.56 & 8.64 \\
\addlinespace
\multicolumn{4}{@{}l}{\textit{False-positive components}} \\
Number of components & 1,045 & 417 & 764 \\
Mean component volume (mL) & 2.68 & 2.83 & 2.04 \\
\bottomrule
\end{tabular}
\end{table}

\begin{table}[H]
\centering
\caption{Lesion detection by the three pretraining strategies, stratified by lesion volume and SUV$_{\max}$ (1,546 reference lesions in 96 lesion-positive test patients). Values are numbers of detected lesions with detection rates (\%) in parentheses. A reference lesion was considered detected if at least one predicted voxel overlapped it.}
\label{tab:lesion-detection}
\small
\setlength{\tabcolsep}{6pt}
\begin{tabular}{@{}l c c c c@{}}
\toprule
Stratum & Lesions & Reconstruction-only & Alignment-only & \modelname{} \\
\midrule
All lesions & 1,546 & 916 (59.3) & 784 (50.7) & 930 (60.2) \\
\addlinespace
\multicolumn{5}{@{}l}{\textit{Lesion volume (mL)}} \\
$<0.5$ & 583 & 178 (30.5) & 92 (15.8) & 176 (30.2) \\
0.5 to $<1$ & 224 & 135 (60.3) & 116 (51.8) & 145 (64.7) \\
1 to $<5$ & 433 & 317 (73.2) & 301 (69.5) & 324 (74.8) \\
5 to $<10$ & 117 & 105 (89.7) & 100 (85.5) & 103 (88.0) \\
$\ge10$ & 189 & 181 (95.8) & 175 (92.6) & 182 (96.3) \\
\addlinespace
\multicolumn{5}{@{}l}{\textit{Lesion SUV$_{\max}$}} \\
$<3$ & 235 & 17 (7.2) & 3 (1.3) & 15 (6.4) \\
3 to $<5$ & 347 & 114 (32.9) & 59 (17.0) & 111 (32.0) \\
5 to $<10$ & 542 & 407 (75.1) & 337 (62.2) & 415 (76.6) \\
$\ge10$ & 422 & 378 (89.6) & 385 (91.2) & 389 (92.2) \\
\bottomrule
\end{tabular}
\end{table}

\bibliographystyle{plainnat}
\bibliography{references}